\documentclass[prl,twocolumn,superscriptaddress,amsmath,amssymb,floatfix]{revtex4-2}

\usepackage{graphicx}
\usepackage{bm}
\usepackage{siunitx}
\usepackage{booktabs}
\usepackage[colorlinks=true,allcolors=blue]{hyperref}
\usepackage[normalem]{ulem}
\usepackage{xcolor}

\graphicspath{{figures/}}

\newcommand{\rs}{r_s}
\newcommand{\rsc}{r_s^{*}}

\newcommand{\uHae}{\,\si{\micro\hartree}/e}
\newcommand{\wpl}{\omega_p}  
\newcommand{\Einf}{E_\infty}
\newcommand{\THF}{T_{\mathrm{HF}}}
\DeclareSIUnit\hartree{Ha}

\begin{document}

\title{Wigner crystallization of the three-dimensional electron gas from neural quantum states}

\author{Gabriel Pescia}
\email[Corresponding author: ]{g.pescia@deeppsi.ai}
\affiliation{DeepPsi}
\author{Sam Azadi}
\affiliation{Department of Physics, University of Oxford, Clarendon Laboratory, Oxford OX1 3PU, United Kingdom}
\author{Max Geier}
\affiliation{DeepPsi}
\author{Timothy Zaklama}
\affiliation{DeepPsi}
\author{Yu-Sheng Li}
\affiliation{DeepPsi}
\author{Liang Fu}
\affiliation{DeepPsi}

\date{\today}

\begin{abstract}
Using a single neural quantum state for ground states of the three-dimensional Coulomb electron gas and reaching up to 226 electrons, we locate its Wigner crystallization from a Fermi fluid into an antiferromagnetic bcc crystal at $\rsc = 100 \pm 2$. This result is verified by a finite-size and fixed-phase diffusion Monte Carlo (DMC) analysis on the trained wave functions, and it resolves long-standing discrepancies in the literature.
\end{abstract}

\maketitle

The crystallization of electrons predicted by Wigner~\cite{Wigner1934} is an archetypal phase transition driven by interactions alone. The Coulomb energy per electron scales as $1/\rs$ and the kinetic energy as $1/\rs^2$, so reducing the density drives the electrons from a liquid into a crystal. The same competition between long-range repulsion and kinetic energy crystallizes electrons on liquid helium~\cite{Grimes1979} and in two-dimensional semiconductors and moir\'e superlattices~\cite{Smolenski2021, Li2021}. In three dimensions, Landau theory predicts a direct liquid--crystal transition to be first order and to favor the body-centered-cubic (bcc) lattice~\cite{Alexander1978}, which also has the lowest Madelung energy of the cubic lattices. Locating the precise transition density $\rsc$ in the homogeneous electron gas remains a long-standing problem in precision many-body theory.

Near the transition the liquid and crystal differ by less than a part in $10^4$ of the total energy~\cite{CeperleyAlder1980, Holzmann2020, AzadiDrummond2022}, and an error of $1\uHae$ in either phase moves $\rsc$ by about $3$. Mean-field theory over-stabilizes broken-symmetry phases and perturbation theory is controlled only at high density~\cite{GellMann1957}. The method of choice is quantum Monte Carlo (QMC), including variational Monte Carlo (VMC) and fixed-node diffusion Monte Carlo (DMC), whose only uncontrolled error is the trial wave function. QMC energies of the electron gas are the gold standard of many-body theory and provide the foundation for the local-density approximation in density functional theory~\cite{CeperleyAlder1980, PerdewZunger1981}. QMC samples many-electron configurations directly in continuous space, at a cost that grows polynomially with system size $N$, so cells of hundreds of electrons can be simulated and extrapolated to infinite size~\cite{Foulkes2001}.

However, existing QMC studies disagree on the critical density $\rsc$ for the crystallization transition. Earlier studies report $\rs = 100$~\cite{CeperleyAlder1980} and between $65$ and $106$~\cite{Ortiz1999, Drummond2004}, while the two most recent studies, both with backflow trial functions for the fluid~\cite{Kwon1998} and extrapolation to infinite size, give $\rsc = 86.6(7)$~\cite{AzadiDrummond2022} versus $113(2)$~\cite{Holzmann2020}.

Recently, neural quantum states~\cite{Carleo2017} in VMC have offered a promising approach to resolve the long-standing problem. Many-body wave functions parametrized by a large neural network have been shown to be highly flexible and expressive. For atoms and molecules, optimized neural network wave functions have achieved variational energies lower than fixed-node DMC with and without backflow~\cite{Pfau2020, Hermann2020, vonGlehn2023}, and a variational energy below fixed-node DMC in the same cell bounds its nodal error from below. In the electron gas~\cite{Pescia2022, Li2022, Wilson2023, Cassella2023, Pescia2024, Gaggioli2026}, a single network captures both the fluid and the crystal~\cite{Cassella2023, Pescia2024, Smith2024}. In three dimensions, however, neural-network studies of Wigner crystallization used cells of at most $36$ electrons, without extrapolation to infinite size~\cite{Cassella2023, Liu2026}. 

In this work, we present a large-scale study of the three-dimensional Coulomb electron gas with one message-passing neural quantum state (MP-NQS)~\cite{Pescia2024}, reaching up to $N = 226$ electrons, extrapolating to infinite size, and quantifying finite-size corrections on the optimized wave functions. From the variational energies, we locate the crystallization transition at $\rsc = 100 \pm 2$. We further perform fixed-phase DMC on the optimized neural network wave function~\cite{Li2026scaling} to remove the residual error of its amplitude, which only slightly moves $\rsc$ to $101 \pm 2$. Comparing with the two recent DMC studies in their own cells~\cite{AzadiDrummond2022, Holzmann2020}, we trace the disagreement with our results to errors of their trial wave functions and of the size extrapolation that differ between their fluid and crystal phases.

\textit{Method.---}
We simulate $N$ electrons in a periodic cell with a neutralizing background and the Ewald interaction. The wave function is a single Slater determinant of backflow orbitals~\cite{Pescia2024}. A message-passing network acting on all electron positions generates the backflow coordinates and an orbital-dependent Jastrow factor, and each orbital is a trainable combination of plane waves evaluated at the backflow coordinates. The fluid and the crystal use the same network and differ only in the initial orbitals: the Fermi sea for the paramagnetic fluid, and Gaussians on the two sublattices of an antiferromagnetic bcc lattice for the crystal. Nothing in the optimization enforces either symmetry. We optimize the parameters by VMC with stochastic reconfiguration~\cite{Sorella1998,Amari1998natural,Chen2024,Goldshlager2024,Rende2024}. The same network, with $\approx 5 \times 10^4$ parameters, is used at every system size, and the statistical errors are below $0.05\uHae$. Fixed-phase DMC~\cite{Ortiz1993}, with the trained complex networks as trial functions, then removes the remaining error of their amplitude (Supplemental Material).

\begin{figure}[t]
  \centering
  \includegraphics[width=\columnwidth]{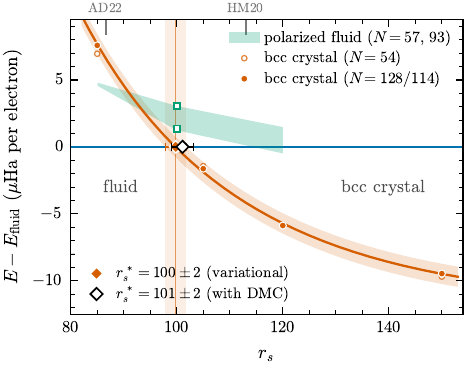}
  \caption{Energy per electron of the antiferromagnetic bcc crystal (orange) and of the fully spin-polarized fluid (green) relative to the paramagnetic fluid (blue line), each extrapolated to infinite $N$. Filled circles: the main cells, crystal $N = 128$ and twist-averaged fluid $N = 114$, each with $\wpl/2N$ added. The fluid is shifted by $-0.03\uHae$, to the mean of five cells at $\rs = 100$. Line: smooth fit. Band: systematic uncertainty of the variational difference ($\pm 0.8\uHae$). Open circles ($N = 54$): the same from the $N = 54$ cells of both phases. Filled diamond and vertical band: the variational transition, $\rsc = 100 \pm 2$. Open diamond: the transition with the fixed-phase DMC correction, our best estimate, interpolated between $\rs = 100$ and $105$ where the correction is measured (fluid from $N = 114$, crystal from $N = 128$), $101 \pm 2$. Ticks at the top: DMC, Azadi and Drummond (AD22)~\cite{AzadiDrummond2022}, and Holzmann and Moroni (HM20)~\cite{Holzmann2020}. Green band: the fully polarized fluid, the spread between the cells $N = 57$ and $93$ (analytic shell correction and $\wpl/2N$). Squares: the twist averages of the two polarized cells at $\rs = 100$.}
  \label{fig:phase}
\end{figure}

\textit{The transition.---}
Figure~\ref{fig:phase} shows the energy of the crystal relative to the fluid, both extrapolated to infinite $N$ as described below. The variational energies alone give $\rsc = 100 \pm 2$. With the fixed-phase DMC correction, our best estimate is
\begin{equation}
  \rsc = 101 \pm 2.
\end{equation}
Since the paramagnetic fluid is stable against all partial polarizations at $\rs = 100$~\cite{Holzmann2020}, crystallization at $\rsc = 101 \pm 2$ preempts itinerant magnetism. Both variational energies are upper bounds, and the fluid, with several times the local-energy variance of the crystal, carries the larger error. At $N = 54$ and $\rs = 100$, fixed-phase DMC lowers the fluid by $1.15(5)\uHae$ and the crystal by $0.44(2)\uHae$. Their difference changes by less than $0.1\uHae$ with the time step and at $\rs = 105$ (Supplemental Material). In the main cells the fluid gains $1.25(4)\uHae$ ($N = 114$) and the crystal $0.78(3)\uHae$ ($N = 128$). The fluid thus gains $0.47\uHae$ more than the crystal, which moves the crossing up by about $1.3$. The remaining error lies in the phase, which fixed-phase DMC inherits from the network and cannot remove. A deeper trial network changes the DMC energy difference by only $0.06(8)\uHae$. The extrapolation to zero variance across networks of different depth, width and basis, a looser check, gives gains of $1.6(3)$ and $0.33(7)\uHae$ at $N = 54$, within $1.6$ standard deviations of DMC, and its excess over the DMC gains puts this error at about $+2$ in $\rsc$ (Supplemental Material).

The uncertainty is dominated by three finite-size terms of $0.3$--$0.5\uHae$ each, the twist correction and the cell-to-cell scatter of the fluid, and the size extrapolation of the crystal. The variational budget adds the network depth and the training drift, together $0.42\uHae$, for a total of $0.76\uHae$ (Table~S7). The DMC shift of $0.47\uHae$ is the size these two entries anticipated, and the DMC value of $\rsc$ lies within the variational band. With DMC these two entries are replaced by its statistics and its dependence on the trial network, for a total of $0.64\uHae$. Following Ref.~\cite{AzadiDrummond2022}, we do not subtract the free-electron residual of canonical twist averaging, which would shift $\rsc$ up by $0.3$.

\begin{figure}[t]
  \centering
  \includegraphics[width=\columnwidth]{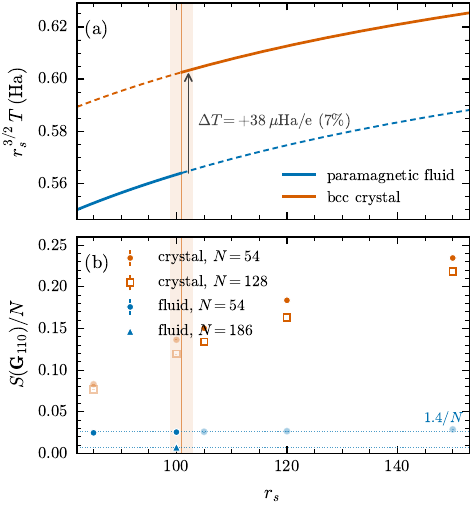}
  \caption{Discontinuities at the transition. (a) Kinetic energy per electron, $\rs^{3/2}\,T$, of the paramagnetic fluid (blue) and the bcc crystal (orange), from the virial theorem applied to fits $a/\rs + b/\rs^{3/2} + c/\rs^2$ of each phase's energy (infinite $N$ as in Fig.~\ref{fig:phase}, with the fixed-phase DMC correction). Solid: stable phase, dashed: metastable. At the transition, $\rsc = 101 \pm 2$ (vertical band), $T$ jumps by $+38\uHae$ ($37$--$41\uHae$ with a fourth term in the fit or leaving out any one density). (b) Bragg peak $S(\mathbf{G})/N = \langle|\rho_{\mathbf{G}}|^2\rangle/N^2$, averaged over the twelve bcc $(110)$ vectors, for the crystal ($N = 54$ and $128$) and the fluid ($N = 54$, and $N = 186$ at $\rs = 100$ on the cell's wave vectors of the same length, triangle). Faded: metastable. In the fluid $S(\mathbf{G}) \approx 1.4$ in both cells (dotted: $1.4/N$), so $S(\mathbf{G})/N$ vanishes as $N \to \infty$.}
  \label{fig:transition}
\end{figure}

As Landau theory anticipates~\cite{Alexander1978}, the transition between the homogeneous fluid and the bcc crystal is first order. The rigid neutralizing background fixes the density, so the two phases cannot coexist at different densities, and the transition appears as a kink in the energy as a function of $\rs$. The virial theorem, $T = -E - \rs\, dE/d\rs$, applied to the energy of each phase, shows how the balance between potential and kinetic energy shifts. At $\rsc$ the kinetic energy jumps up by $38\uHae$ ($7\%$) and the potential energy down by the same amount (Fig.~\ref{fig:transition}a), so the crystal pays in zero-point motion what it gains in correlation. The order parameter, the Bragg peak $S(\mathbf{G})/N$ at the bcc $(110)$ vectors, is $0.12$--$0.15$ in the crystal near $\rsc$ ($\rs = 100$--$105$, $N = 54$ and $128$) and of order $1/N$ in the fluid, where it vanishes in the thermodynamic limit (Fig.~\ref{fig:transition}b). The fully polarized fluid lies $1.4$--$3.1\uHae$ above the paramagnetic fluid at $\rs = 100$ and, as in Refs.~\cite{AzadiDrummond2022, Holzmann2020}, is not stable at any density that we consider. The ferromagnetic bcc crystal lies $0.55\uHae$ ($\rs = 100$) and $1.0\uHae$ ($\rs = 105$) above the antiferromagnetic one ($N = 54$), so the crystal is antiferromagnetic at the transition.

\begin{table}[t]
  \caption{Energies per electron ($\uHae$) at $\rs = 100$ in the thermodynamic limit, from this work and from the two recent DMC studies, AD22~\cite{AzadiDrummond2022} and HM20~\cite{Holzmann2020}. $\Delta E$: crystal $-$ fluid. DMC: with the fixed-phase DMC correction. In parentheses: the difference from our variational energy. $^a$Crystal of Ref.~\cite{Drummond2004}, used by HM20. $2.1\uHae$ of the difference is the same-cell gap, the rest the size extrapolation of primitive cells (Supplemental Material). $^b$Finite time step, about $0.7\uHae$ lower at zero time step.}
  \label{tab:tl}
  \centering
  \footnotesize
  \setlength{\tabcolsep}{2pt}
  \begin{tabular}{l c c c c}
    \toprule
    & crystal & fluid & $\Delta E$ & $\rsc$ \\
    \midrule
    this work, VMC & $-7680.1$ & $-7680.0$ & $-0.1$ & $100(2)$ \\
    this work, DMC & $-7680.9$ & $-7681.2$ & $+0.3$ & $101(2)$ \\
    AD22 & $-7676.9$\,$(+3.2)$ & $-7670.2^b$\,$(+9.8)$ & $-6.7$ & $86.6(7)$ \\
    HM20 & $-7676.5^a$\,$(+3.6)$ & $-7682.5$\,$(-2.5)$ & $+6.0$ & $113(2)$ \\
    \bottomrule
  \end{tabular}
\end{table}

\textit{Thermodynamic limit and comparison with DMC.---}%
Two leading finite-size effects separate a periodic cell from the infinite system. The first is common to all phases. Perfect screening and the $f$-sum rule fix the static structure factor at small wave vector, $S(k) \to k^2/2\wpl$ with $\wpl = \sqrt{3/\rs^3}$, and the energy per electron then approaches its limit as $-\wpl/2N$~\cite{Chiesa2006, Drummond2008, Holzmann2016}. Our trained wave functions obey this. Their small-$k$ structure factor extrapolates to within $4\%$ of $k^2/2\wpl$, and in our cubic cells free fits of the energy against $1/N$ match the plasmon slope to $3\%$ at $\rs = 100$ and to within $7\%$ over $\rs = 85$--$105$. The second effect is the shell structure of the Fermi sea of the fluid, which we remove by twist averaging~\cite{Lin2001, AzadiDrummond2022}. The crystal has no Fermi surface, and twisting it changes its energy by less than $0.4\uHae$. The corrections $\wpl/2N$ differ between cells by up to $18\uHae$ (fluid) and $47\uHae$ (crystal). With $\wpl/2N$ added, the twist-averaged fluid in five cells, $N = 38$--$186$, lies within $0.8\uHae$ of its mean, except $N = 66$, $1.8\uHae$ below. The crystal cells, $N = 16$--$128$, agree within $1.6\uHae$. With the fixed-phase DMC correction, the crystal at $N = 54$ and $128$ agrees within $0.1\uHae$, so the remaining size trend of the variational crystal, whose variance per electron doubles between these cells, is a loss of variational accuracy rather than a finite-size effect.

Table~\ref{tab:tl} compares our thermodynamic limit with those of the two DMC studies. In their own cells our variational energies lie below fixed-node DMC, so the exact energies of those cells lie at least this far below the published ones. The fluid of AD22 lies $7.0\uHae$ above ours in its own cell, with a local-energy variance $20$ times ours. The fluid of HM20 lies $1.4\uHae$ above ours in its own cell ($N = 66$), and their zero-variance extrapolation $0.25\uHae$ above. HM20 use the crystal of Ref.~\cite{Drummond2004}, which lies $2.1\uHae$ above ours in its own cell and $3.6\uHae$ above in the thermodynamic limit, where its extrapolation from primitive cells has $1.45$ times the plasmon slope. Primitive cells carry a larger shape-dependent size term than our cubic ones, so this steeper slope is largely legitimate (Supplemental Material). Their fluid, extrapolated to zero variance with a size correction $1.0\uHae$ smaller than $\wpl/2N$, lies $2.5\uHae$ below ours ($1.3\uHae$ below our DMC-corrected fluid). Most of this is a property of their cell, $N = 66$: our own fluid in it is the lowest of our five cells, $1.8\uHae$ below the five-cell mean.

These differences account for the direction of both deviations. The fluid of AD22 lies too high, which favors the crystal and moves $\rsc$ to higher density. HM20 combine a crystal that lies too high with a fluid cell that lies low, which favors the fluid and moves $\rsc$ to lower density. For AD22 the differences also account for the magnitude: applied to our crystal--fluid curve, they move the crossing to $\rs = 86.5$, their published value.

\textit{Conclusion.---}%
One neural quantum state describes both phases of the three-dimensional electron gas, with variational energies below fixed-node DMC in the cells of earlier studies. With finite-size corrections verified on the trained wave functions, these variational energies alone place the first-order transition from the paramagnetic fluid to an antiferromagnetic bcc lattice at $\rsc = 100 \pm 2$. Fixed-phase DMC on top moves it to $101 \pm 2$ and provides an independent check of the variational error budget, shifting the crystal--fluid difference by $0.47\uHae$ against $0.42\uHae$ from the budget's wave-function entries. A deeper trial network changes the DMC energy difference by only $0.06(8)\uHae$, while a zero-variance extrapolation across networks, a looser check, puts the remaining error of the phase at about $+2$ in $\rsc$. The two earlier DMC calculations, $14$ (AD22) and $12$ (HM20) away, deviate in opposite directions because their trial functions and size extrapolations differ between the fluid and the crystal, an imbalance that one wave function and one extrapolation for both phases remove. A neural quantum state, with an error budget checked against fixed-phase DMC, here settles a quantitative question for interacting fermions in an extended system on its own, thermodynamic limit included, rather than serving only as an improved trial function for DMC.

We compare the homogeneous fluid with commensurate crystals only. Hartree--Fock theory finds metallic incommensurate crystals between the Fermi gas and the Wigner crystal, and correlation may move them close to crystallization~\cite{Baguet2013}. One network in larger cells could test this. In two dimensions, a single neural network in one cell, with size corrections from DMC, placed crystallization at $\rs = 37(1)$~\cite{Smith2024}, at lower density than the DMC value of $31(1)$~\cite{DrummondNeeds2009}, and improved DMC has since moved it to $35(1)$~\cite{AzadiDrummondVinko2024}. The same treatment, one wave function for both phases with the size extrapolation verified on it and fixed-phase DMC on top, applies there, to Wigner crystals in moir\'e systems~\cite{Geier2025, Luo2024, Li2024moire} and to other strongly correlated electron systems.

\bibliography{refs}

\clearpage
\onecolumngrid
\setcounter{figure}{0}
\setcounter{table}{0}
\setcounter{equation}{0}
\setcounter{section}{0}
\setcounter{page}{1}
\renewcommand{\thefigure}{S\arabic{figure}}
\renewcommand{\thetable}{S\arabic{table}}
\renewcommand{\theequation}{S\arabic{equation}}
\renewcommand{\thesection}{S\Roman{section}}
\renewcommand{\thepage}{S\arabic{page}}
\renewcommand{\theHfigure}{S\arabic{figure}}
\renewcommand{\theHtable}{S\arabic{table}}
\renewcommand{\theHequation}{S\arabic{equation}}
\renewcommand{\theHsection}{S\arabic{section}}
\setcounter{secnumdepth}{3}

\begin{center}
  {\large\bfseries Supplemental Material: Wigner crystallization of the three-dimensional electron gas from neural quantum states\par}
\end{center}
\vspace{1em}

\section{Hamiltonian and simulation cells}
\label{sec:cells}
We simulate $N$ electrons in a periodic cell of volume $\Omega$ with a uniform neutralizing background (the jellium model). In Hartree atomic units the Hamiltonian is given by
\begin{equation}
  \hat H = -\frac{1}{2}\sum_{i=1}^{N} \nabla_i^2 + \sum_{i<j} v_E(\mathbf r_i - \mathbf r_j) + \frac{N}{2}\, v_M ,
  \label{eq:hamiltonian}
\end{equation}
where $v_E$ is the Ewald interaction~\cite{Ewald1921}, the electrostatic energy of a point charge, its periodic images and a compensating uniform background,
\begin{equation}
  v_E(\mathbf r) = \sum_{\mathbf R} \frac{\operatorname{erfc}(\kappa|\mathbf r + \mathbf R|)}{|\mathbf r + \mathbf R|}
  + \frac{4\pi}{\Omega} \sum_{\mathbf G \neq 0} \frac{e^{-G^2/4\kappa^2}}{G^2}\, e^{i\mathbf G\cdot\mathbf r}
  - \frac{\pi}{\kappa^2 \Omega},
  \label{eq:ewald}
\end{equation}
where $\mathbf R$ and $\mathbf G$ are the lattice and reciprocal-lattice vectors of the simulation cell, respectively.
The Madelung constant $v_M = \lim_{r\to 0}\,[v_E(\mathbf r) - 1/r]$ accounts for the interaction of each electron with its own images and the background. The uniform density is set by the Wigner--Seitz radius, $\Omega/N = 4\pi \rs^3/3$ with $\rs$ in bohr, and energies are quoted per electron, in $\si{\micro\hartree}$ ($\uHae$). We use the Ewald interaction throughout, for training and for the reported energies, as in Ref.~\cite{AzadiDrummond2022}, so that energies in the same cell can be compared directly.

\paragraph*{Simulation cells.} The fluid and the crystal are simulated in simple-cubic cells, $\Omega = L^3$. To simulate the paramagnetic fluid state ($N/2$ electrons of each spin), $N$ is chosen to close a plane-wave shell for each spin at the $\Gamma$ point: $N = 38$, $54$, $66$, $114$ and $186$ ($19$, $27$, $33$, $57$ and $93$ per spin). The fully polarized fluid uses $N = 57$ and $93$. The crystal is an antiferromagnetic bcc crystal, with the two simple-cubic sublattices of the bcc lattice carrying opposite spins. The cubic simulation cell holds $n^3$ conventional bcc cells, $N = 2n^3 = 16$, $54$ and $128$. At $N = 54$ both phases share the same cell, so their energy difference at finite $N$ contains no difference in cell geometry. For a direct comparison with earlier calculations we also simulate the paramagnetic fluid in the primitive fcc cells of Ref.~\cite{AzadiDrummond2022} ($N = 130$ and $226$), the crystal in the primitive bcc cell of Ref.~\cite{Drummond2004} ($N = 64$), and both phases in the rectangular cell of Ref.~\cite{Liu2026} ($N = 36$).

\paragraph*{Twisted boundary conditions.} To remove the shell effects arising from the Fermi surface in the fluid state we also impose twisted boundary conditions~\cite{Lin2001},
\begin{equation}
  \Psi(\dots, \mathbf r_i + \mathbf R, \dots) = e^{i\boldsymbol\theta\cdot\mathbf R}\, \Psi(\dots, \mathbf r_i, \dots),
  \label{eq:twist}
\end{equation}
for every electron $i$ and lattice vector $\mathbf R$ of the simulation cell. The single-particle plane waves then carry momenta $\mathbf G + \boldsymbol\theta$, and we occupy the $N/2$ lowest $|\mathbf G + \boldsymbol\theta|$ for each spin ($N$ for the polarized fluid). We write $\boldsymbol\theta = \sum_\alpha \theta_\alpha \mathbf g_\alpha$, with $\mathbf g_\alpha$ the primitive reciprocal-lattice vectors of the simulation cell and $\theta_\alpha \in [-1/2, 1/2)$. By the cubic symmetry of the simulation cell, it suffices to sample the irreducible wedge $0 \le \theta_x \le \theta_y \le \theta_z \le 1/2$ (see Sec.~\ref{sec:fs}).

\section{Wave function and optimization}
\label{sec:method}
We use the message-passing neural quantum state (MP-NQS) of Ref.~\cite{Pescia2024}, with a single Slater determinant of backflow orbitals. The backflow and an orbital-dependent Jastrow factor are generated by a message-passing network acting on all electron positions ($T = 3$ message-passing steps, width 32). The network has 47,530 parameters at every system size, and the mixing matrix $C$ below adds a number of parameters that grows with the basis size and $N$. The wave function is periodic and antisymmetric by construction. Each orbital is expanded in the lowest plane waves of the cell ($123$ at $N = 54$, $257$ at $N = 114$, $305$ at $N = 128$),
\begin{equation}
  \phi_j(\mathbf r_i) = \sum_{m} C_{mj}\, e^{i(\mathbf G_m + \boldsymbol\theta)\cdot \mathbf b_i}\, e^{J_m(\mathbf r_i)},
  \label{eq:orbitals}
\end{equation}
where $\mathbf b_i$ is the backflow coordinate of electron $i$ and $J_m$ the Jastrow factor of plane wave $m$, both functions of all electron positions, and $C$ is a trainable complex mixing matrix, separate for each spin. The two phases differ only in the initial $C$:
\begin{itemize}
  \item \emph{Fluid}: $C$ selects the $N/2$ lowest $|\mathbf G_m + \boldsymbol\theta|$ for each spin, the Fermi sea of the twist $\boldsymbol\theta$ (Sec.~\ref{sec:cells}).
  \item \emph{Crystal}: $C_{mj} = e^{-|\mathbf G_m|^2 w^2/2}\, e^{-i\mathbf G_m\cdot\mathbf R_j}$, the plane-wave expansion of periodic Gaussians of width $w$ on the bcc sites $\mathbf R_j$, spin up on one simple-cubic sublattice and spin down on the other. We take $w = 0.67\,\rs\,(100/\rs)^{1/4}$, close to the optimized Gaussian width of Ref.~\cite{AzadiDrummond2022}.
\end{itemize}
The network is the same for both phases, and nothing in the training forces either symmetry: the crystal can melt and the fluid can localize. The parameters are optimized by stochastic reconfiguration~\cite{Sorella1998} in the SPRING form~\cite{Goldshlager2024} (learning rate $0.01$--$0.025$), with 2048 walkers for the main runs sampled by Metropolis-adjusted Langevin dynamics.

\section{Training and convergence}
\label{sec:training}
\begin{figure}[t]
  \centering
  \includegraphics[width=\textwidth]{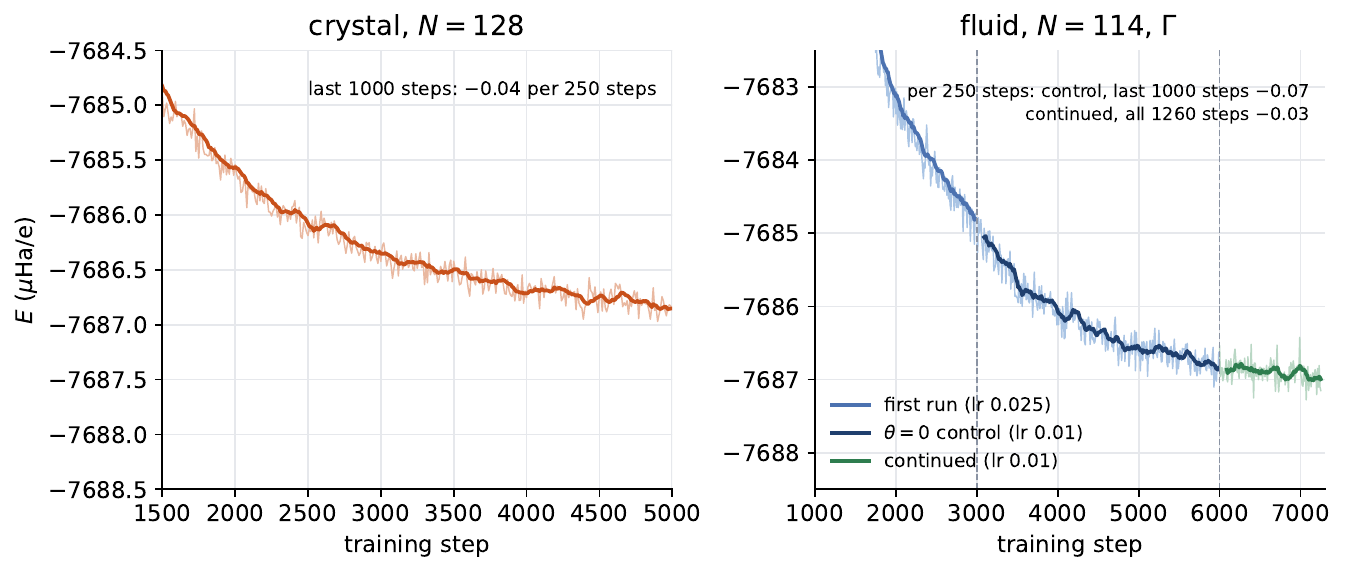}
  \caption{Training at $\rs = 100$ for the cells of the main result. Left: crystal, $N = 128$. Right: fluid, $N = 114$, $\Gamma$ point: the first run (lr $0.025$, 3000 steps), its continuation as the $\theta = 0$ control (lr $0.01$, 3000 steps), and a further continuation with the step of the mixing matrix $C$ scaled down (lr $0.01$, 1260 steps), which stays flat. Thin: energy per step, thick: 100-step running mean. The drift over the last 1000 steps is given in each panel.}
  \label{fig:training}
\end{figure}

Each $\Gamma$-point state is trained from scratch, the fluid from a plane-wave Slater determinant and the crystal from localized orbitals on the bcc sites. The twisted runs and their controls continue from the converged $\Gamma$ network, except at $N = 38$ and $186$ (Sec.~\ref{sec:fluid}). We stop training when the energy changes by at most about $0.1\uHae$ per 250 steps, measured by a linear fit over the last 1000 steps, and compute the energy in a separate inference run with fixed parameters. The runs of the main cells meet this criterion (Fig.~\ref{fig:training}). At $N = 186$ the control and twist 7 developed a heavy tail in the local energy in their last 300 steps, and we evaluate them at step 2200 (Table~\ref{tab:twistE_large}). Figure~\ref{fig:training} shows the two training runs our result rests on at $\rs = 100$: the crystal at $N = 128$ ($-0.04\uHae$ per 250 steps at the end) and the fluid at $N = 114$, whose first run was not converged and was continued as the $\theta = 0$ control ($-0.07\uHae$ per 250 steps at the end). The result uses this control. A further 1260 steps lower it at a rate of only $0.03\uHae$ per 250 steps, about $0.15\uHae$ in total. The twisted $N = 114$ runs end at $-0.05$ to $-0.08\uHae$ per 250 steps. The remaining drift enters the error budget (Sec.~\ref{sec:errors}).

\section{Finite-size effects}
\label{sec:fs}
\subsection{Leading long-range term}
With the Ewald interaction, the energy per electron of a finite cell differs from the thermodynamic limit by a smooth term that falls off as $1/N$ (as well as shell oscillations for the fluid, see Sec.~\ref{sec:fluid}). The smooth term comes from the long-wavelength charge fluctuations that a cell of finite size cannot resolve~\cite{Chiesa2006, Drummond2008, Holzmann2016}. Its potential part is fixed by the static structure factor at small wave vector,
\begin{equation}
  \Delta V_N = \frac{2\pi}{\Omega} \lim_{k\to 0} \frac{S(k)}{k^2},
  \label{eq:dv}
\end{equation}
and its kinetic part by the long-range $1/k^2$ behavior of the two-body correlation function~\cite{Chiesa2006}. For any phase of the electron gas, perfect screening and the $f$-sum rule give $S(k) \to k^2/2\wpl$ at small $k$~\cite{GiulianiVignale2005, Holzmann2016}, with the plasma frequency $\wpl = \sqrt{3/\rs^3}$. The potential and kinetic parts contribute equally, $\Delta V_N = \Delta T_N = \wpl/4N$~\cite{Chiesa2006}.
To leading order, therefore, we get
\begin{equation}
  \Einf = E_N + \frac{\wpl}{2N} + O\!\left(N^{-4/3}\right),
  \label{eq:plasmon}
\end{equation}
for the fluid and the crystal alike. The next-order term scales as $N^{-4/3}$, as $\rs^{-2} N^{-4/3}$ for the fluid~\cite{Drummond2008, AzadiDrummond2022}, and its coefficient depends on the shape of the cell (Sec.~\ref{sec:comparison} and below).

\begin{table}[htb]
  \caption{Finite-size extrapolation per density. $\wpl/2$: coefficient of the leading-order correction. For each phase: the sizes $N$ and the slope $b$ of a free fit $E_N = \Einf + b/N$, in units of $-\wpl/2$. Crystal: $\Gamma$ point, $N = 16$, $54$ and $128$. Fluid: twist-averaged $N = 54$ ($T = 3$) and $114$, and at $\rs = 100$ all five cells, $N = 38$--$186$. $\delta_N = \Einf - (E_N + \wpl/2N)$ in $\uHae$: for the crystal at $N = 128$ [Eq.~\eqref{eq:crystal_delta}], for the fluid at $N = 114$ the twist-average shift relative to $\Gamma$ ($^*$from the fit $C/\rs^2$, Fig.~\ref{fig:dtw}).}
  \label{tab:slopes}\label{tab:crystal}
  \centering
  \setlength{\tabcolsep}{8pt}\renewcommand{\arraystretch}{1.25}
  \begin{tabular}{rc ccc ccc}
    \toprule
    & & \multicolumn{3}{c}{crystal} & \multicolumn{3}{c}{fluid} \\
    \cmidrule(lr){3-5} \cmidrule(lr){6-8}
    $\rs$ & $\wpl/2$ (mHa) & $N$ & $b/(-\wpl/2)$ & $\delta_{128}$ & $N$ & $b/(-\wpl/2)$ & $\delta_{114}$ \\
    \midrule
    85  & 1.105 & 16, 54, 128 & 0.98 & $-0.38$ & 54, 114 & 0.96 & $-1.22$ \\
    100 & 0.866 & 16, 54, 128 & 1.03 & $0.25$  & 38--186 & 0.99 & $-0.74$ \\
    105 & 0.805 & 16, 54, 128 & 1.04 & $0.30$  & 54, 114 & 0.93 & $-0.56$ \\
    120 & 0.659 & 16, 54, 128 & 1.06 & $0.47$  & 54, 114 & 0.90 & $-0.54^*$ \\
    150 & 0.471 & 16, 54, 128 & 1.09 & $0.45$  & 54, 114 & 0.86 & $-0.35^*$ \\
    \bottomrule
  \end{tabular}
\end{table}

\begin{figure}[t]
  \centering
  \includegraphics[width=\textwidth]{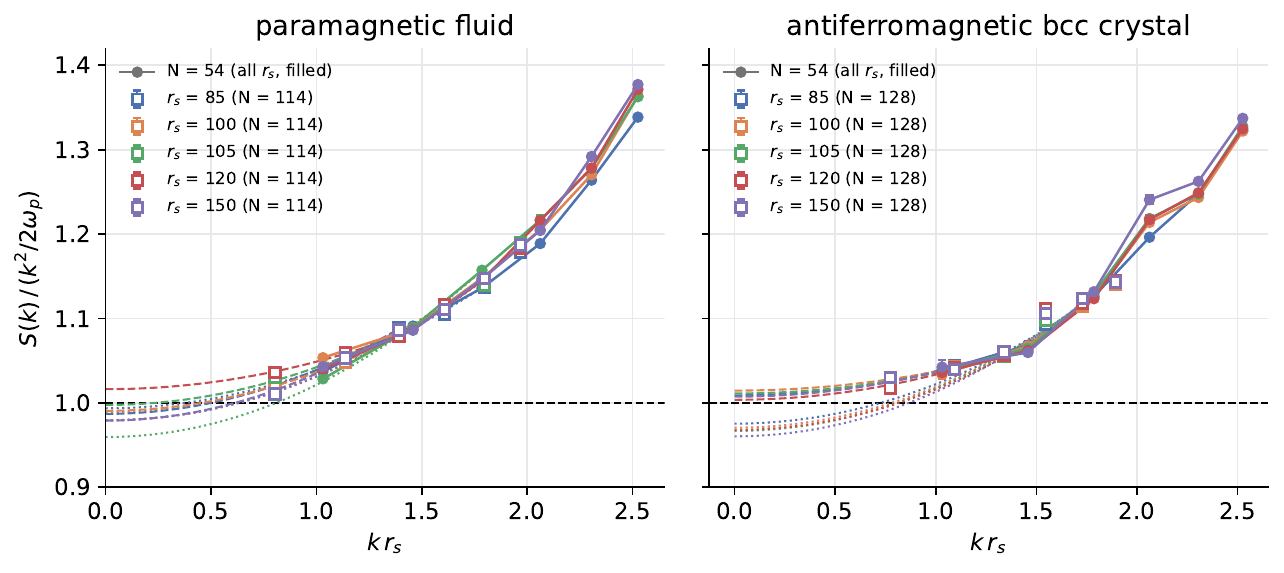}
  \caption{Static structure factor $S(k)$ of the trained wave functions at the smallest wave vectors of the cell, divided by the exact long-wavelength limit $k^2/2\wpl$. Left: fluid, right: crystal. Filled circles: $N = 54$ at $\rs = 85$--$150$, open squares: the larger cells, fluid $N = 114$ ($\rs = 85$--$150$) and crystal $N = 128$ ($\rs = 85$--$150$), which reach smaller $k$ (40 sampled sets of 2048 walkers each). Dotted ($N = 54$) and dashed (larger cells) lines: fits $S = c k^2 + d k^4$ to the three smallest shells, extrapolated to $k = 0$. The intercepts $c/(1/2\wpl)$, which measure the coefficient of the potential part of Eq.~\eqref{eq:plasmon}, are $0.96$--$0.99$ (fluid) and $0.96$--$0.98$ (crystal) at $N = 54$, and $0.98$--$1.02$ (fluid, $N = 114$) and $1.00$--$1.02$ (crystal, $N = 128$) in the larger cells.}
  \label{fig:sk}
\end{figure}

We test Eq.~\eqref{eq:dv}, the long-wavelength limit $S(k) \to k^2/2\wpl$, directly on our trained wave functions by sampling the structure factor at the smallest wave vectors of the simulation cell. Figure~\ref{fig:sk} shows $S(k)/(k^2/2\wpl)$ together with its extrapolation to $k = 0$. The extrapolated values agree with the exact limit to within $4\%$ for the fluid and the crystal at all densities. A sharp Fermi surface adds a $k^3$ term in the fluid. With it, the fit of the five smallest shells improves for the fluid but not for the crystal, and the fluid intercepts at $N = 114$ lie between $0.93$ and $1.08$. A fit with $k^3$ in place of $k^4$ does not describe the data. The free fit of the energies across the cells, $0.99 \times (-\wpl/2)$ (below), does not depend on the form of $S(k)$ and is the tighter test.

If Eq.~\eqref{eq:plasmon} holds, a free fit $E_N = \Einf + b/N$ must give $b = -\wpl/2$. At $\rs = 100$ we find $b = 1.03 \times (-\wpl/2)$ for the crystal ($N = 16$, $54$, $128$) and $b = 0.99 \times (-\wpl/2)$ for the twist-averaged fluid ($N = 38$, $54$, $66$, $114$, $186$) (Fig.~\ref{fig:longrange}). The fitted slopes at all densities (Table~\ref{tab:slopes}) agree with $-\wpl/2$ to within $14\%$, and near the transition ($\rs = 85$--$105$) to within $4\%$ (crystal) and $7\%$ (fluid). Adding $\wpl/2N$ to the energies of the different cells removes almost all of their size dependence. The crystal energies at $N = 16$, $54$ and $128$ spread over $48.9\uHae$ before and $1.6\uHae$ after the correction, and the twist-averaged fluid at $N = 38$--$186$ over $18.0\uHae$ before and $2.6\uHae$ after ($0.80\uHae$ without $N = 66$, Sec.~\ref{sec:cross}). The remaining finite-size contribution is treated separately for each phase in the next two subsections.

\subsection{Crystal}
\label{sec:crystal}
\begin{figure}[t]
  \centering
  \includegraphics[width=0.49\textwidth]{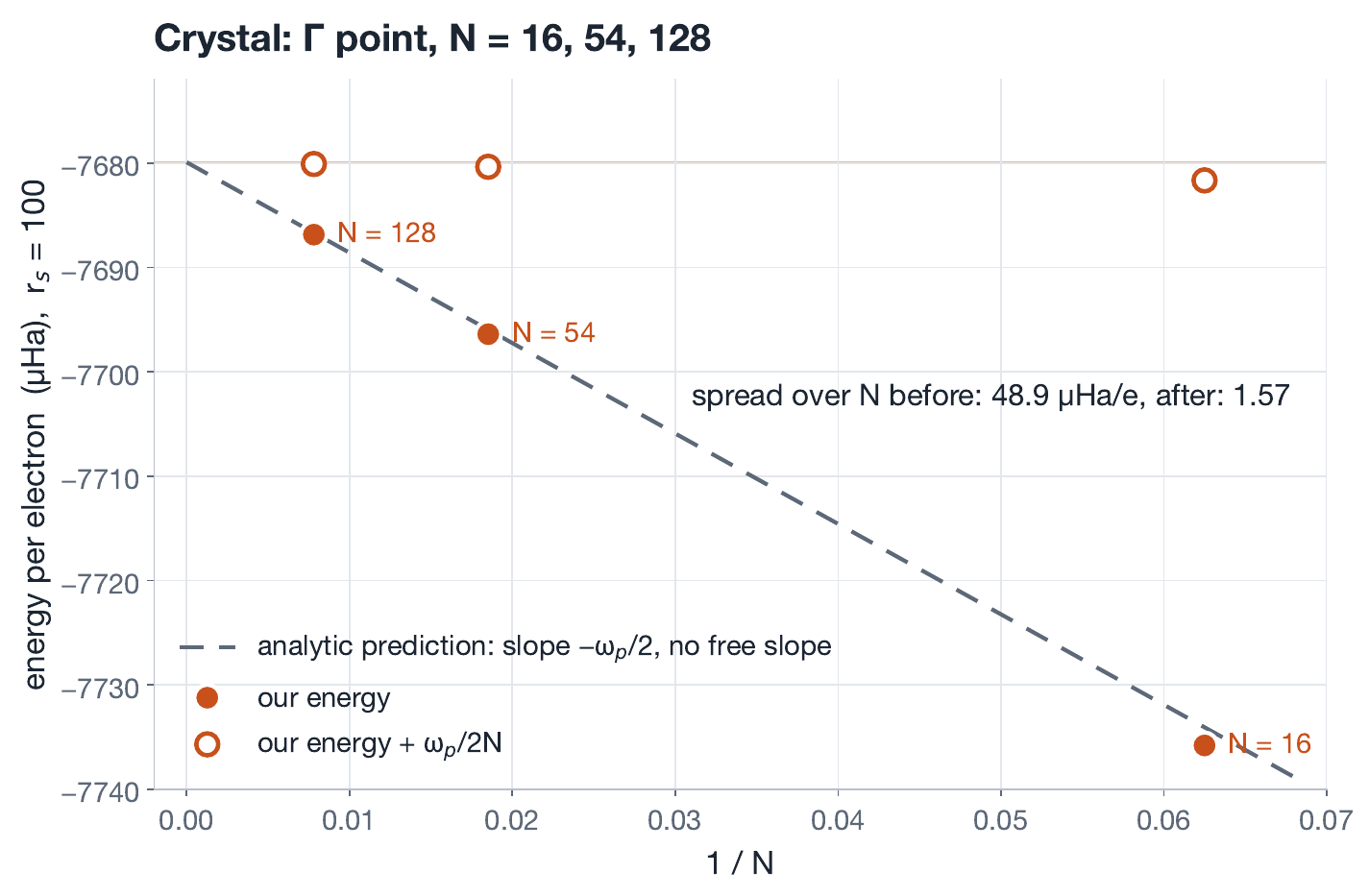}\hfill
  \includegraphics[width=0.49\textwidth]{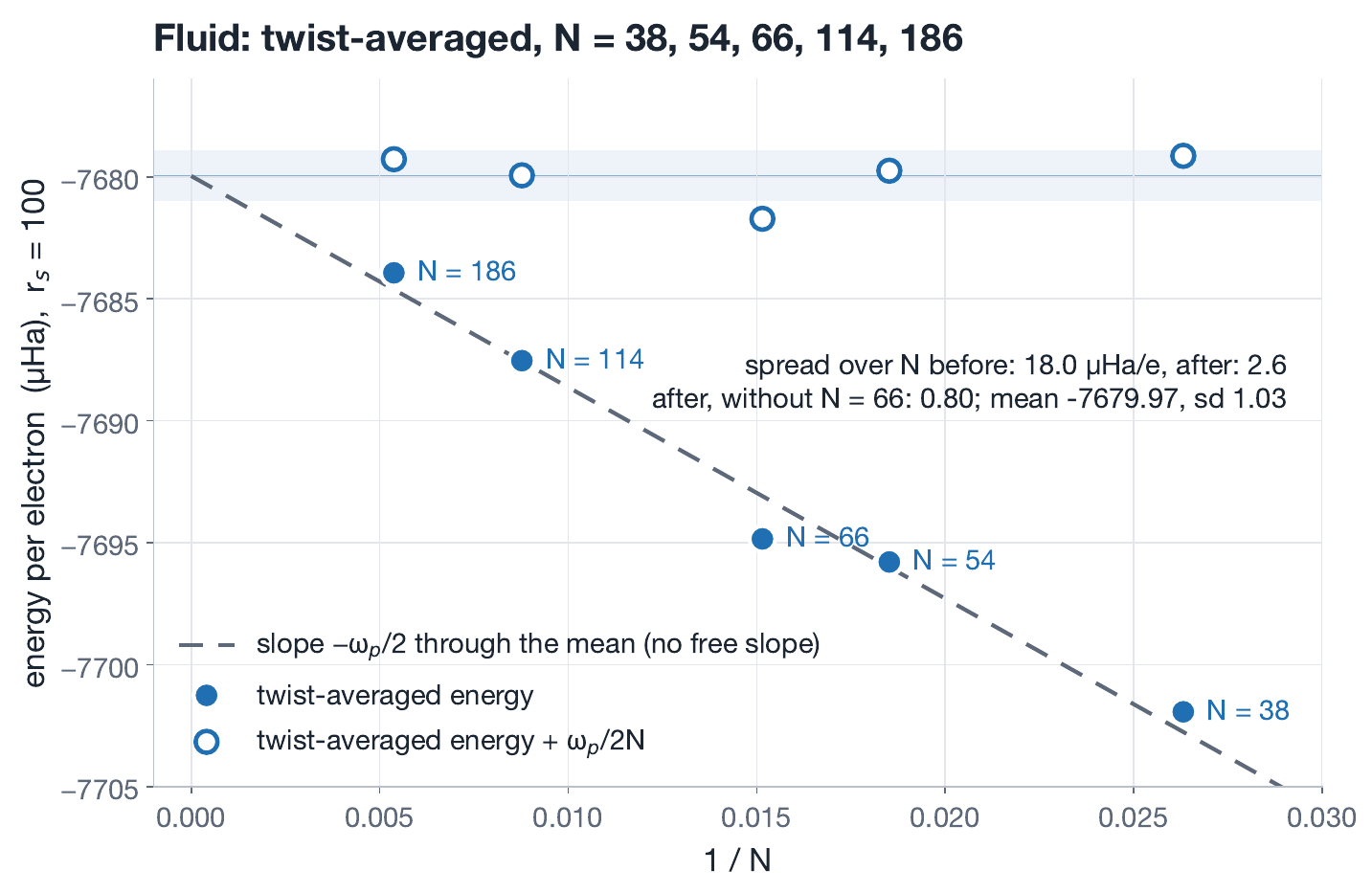}
  \caption{Size dependence at $\rs = 100$ and the plasmon term $\wpl/2N$. Left: crystal, $\Gamma$ point, $N = 16$, $54$, $128$. Right: twist-averaged fluid, $N = 38$, $54$, $66$, $114$ and $186$. Filled: our energies. Open: the same plus $\wpl/2N$, which is flat if the plasmon term is the whole size dependence. Dashed: slope $-\wpl/2$ through the extrapolated energy (crystal) and through the five-cell mean (fluid). Right, solid line and band: mean and standard deviation of the five fluid cells after $\wpl/2N$.}
  \label{fig:longrange}
\end{figure}

The crystal has localized orbitals and no Fermi surface, so its energy carries no shell oscillations and depends only weakly on the boundary condition. At $N = 54$ and $\rs = 100$, twists 1 and 2 of Table~\ref{tab:twists}, each trained for 3000 further steps from the $\Gamma$ network, lie only $0.39$ and $0.28\uHae$ below the $\Gamma$ energy. This includes the effect of the further training, which lowers the $\theta = 0$ controls of the fluid by $0.16$--$0.27\uHae$ (Sec.~\ref{sec:fluid}). As in Ref.~\cite{AzadiDrummond2022}, we therefore do not twist-average the crystal and extrapolate the $\Gamma$-point energies directly. We compute the antiferromagnetic bcc crystal at $N = 16$, $54$ and $128$ at every density ($\rs = 85$, $100$, $105$, $120$ and $150$), and fit
\begin{equation}
  E_N = \Einf + \frac{b}{N}
  \label{eq:crystal_fit}
\end{equation}
at each density, with $b$ free. The correction beyond $\wpl/2N$ is small, e.g.\ at $N = 128$,
\begin{equation}
  \delta_{128} = \Einf - \left(E_{128} + \frac{\wpl}{2 \cdot 128}\right),
  \label{eq:crystal_delta}
\end{equation}
which lies between $-0.38$ and $0.47\uHae$ at all densities (Table~\ref{tab:crystal}). The three sizes lie on the line of Eq.~\eqref{eq:crystal_fit} to within $0.01$--$0.20\uHae$ at $\rs = 100$, $105$, $120$ and $150$ (Fig.~\ref{fig:longrange} for $\rs = 100$). At $\rs = 85$ the residuals reach $0.27\uHae$ ($N = 54$).

The form of the residual beyond $\wpl/2N$ is not determined by our data. Fitting $E_N + \wpl/2N$ with a term $c N^{-4/3}$, the form of the next-order term of Ref.~\cite{Drummond2008}, instead of $c/N$ describes the sizes equally well and changes $\Einf$ by $0.10$--$0.24\uHae$. We take this difference as the uncertainty of the crystal extrapolation (Sec.~\ref{sec:errors}).

\paragraph*{Cell shape.} The coefficient of the $N^{-4/3}$ term depends on the shape of the cell. For the harmonic crystal at $\rs = 100$, the phonon zero-point energy, computed from the Ewald dynamical matrix, gives a shape term four to five times larger in primitive bcc cells ($N = 64$--$216$) than in our cubic cells ($N = 54$--$250$). Our own crystal in the primitive $N = 64$ cell lies $4.5\uHae$ below our thermodynamic limit after $\wpl/2N$, an effective slope of $1.33$ times the plasmon term. Extrapolations from primitive cells therefore have a steeper slope than $\wpl/2N$.

\subsection{Fluid: twist averaging}
\label{sec:fluid}
In a finite cell the occupied plane waves of the fluid form a closed shell with a different kinetic energy from the infinite Fermi sphere. This shell effect oscillates with $N$ and is not captured by Eq.~\eqref{eq:plasmon}. We remove it by twist averaging~\cite{Lin2001}: the thermodynamic limit corresponds to averaging the energy uniformly over all twists $\boldsymbol\theta$ of Eq.~\eqref{eq:twist},
\begin{equation}
  E_{\mathrm{TA}} = \int_{\mathrm{BZ}} \frac{d^3\theta}{V_{\mathrm{BZ}}}\, E(\boldsymbol\theta),
  \qquad
  \Einf = E_{\mathrm{TA}} + \frac{\wpl}{2N}.
  \label{eq:ta}
\end{equation}
Following Ref.~\cite{AzadiDrummond2022}, we do not subtract the residual that canonical twist averaging (fixed $N$ at every twist) leaves for free electrons, $+0.23\uHae$ at $N = 54$, $+0.10\uHae$ at $N = 114$ and $+0.04\uHae$ at $N = 186$ ($\rs = 100$). Subtracting it would lower the fluid's energy and move $\rsc$ up by about $0.3$ in our main cell. A list of all twists used in this work is given in Table~\ref{tab:twists}.
\begin{table}[htb]
  \caption{The eight random twists, in fractions of the reciprocal-lattice vectors (irreducible wedge). The same twists are used at every density. At $N = 54$ (and for the polarized fluid at $N = 57$) all eight, at $N = 38$ all eight with 4 and 6 replaced (Table~\ref{tab:twistE38}), at $N = 114$ (and for the polarized fluid at $N = 93$) twists 1, 2, 5 and 6, at $N = 186$ twists 1, 2, 5 and 7, and at $N = 66$ all eight with 3 and 4 replaced (Table~\ref{tab:twistE_large}). The energies are in Tables~\ref{tab:twistE}, \ref{tab:twistE_large} and \ref{tab:twistE38}.}
  \label{tab:twists}
  \centering
  \begin{tabular}{cccc}
    \toprule
    twist & $\theta_x$ & $\theta_y$ & $\theta_z$ \\
    \midrule
    1 & 0.0721 & 0.2559 & 0.4752 \\
    2 & 0.2046 & 0.2748 & 0.4139 \\
    3 & 0.0138 & 0.2691 & 0.3768 \\
    4 & 0.1516 & 0.1649 & 0.3942 \\
    5 & 0.0670 & 0.2016 & 0.2267 \\
    6 & 0.1017 & 0.1312 & 0.3752 \\
    7 & 0.1308 & 0.1492 & 0.4071 \\
    8 & 0.0460 & 0.3001 & 0.3643 \\
    \bottomrule
  \end{tabular}
\end{table}

\paragraph*{Twisted runs.} At $\rs = 85$, $100$ and $105$ we use the twists of Table~\ref{tab:twists} (all eight at $N = 54$, four at $N = 114$), drawn once uniformly from the irreducible wedge $0 \le \theta_x \le \theta_y \le \theta_z \le 1/2$. Each twisted state starts from the converged $\Gamma$-point network, with the orbital mixing reset to the plane-wave occupation of that twist, and is trained for 3000 further steps. At $N = 186$ this start is unstable, and the twists are instead trained from scratch with the $\Gamma$ recipe (2500 steps, Sec.~\ref{sec:cross}), as are the control and twists at $N = 38$ (5000 steps). Training continues to lower the energy at a small rate, so we compare every twisted run with a $\theta = 0$ control trained in exactly the same way from the same start. At $N = 54$ the $\theta = 0$ controls lie $0.16$--$0.27\uHae$ below the original $\Gamma$-point energies ($\rs = 85$--$105$).

\begin{figure}[t]
  \centering
  \includegraphics[width=\textwidth]{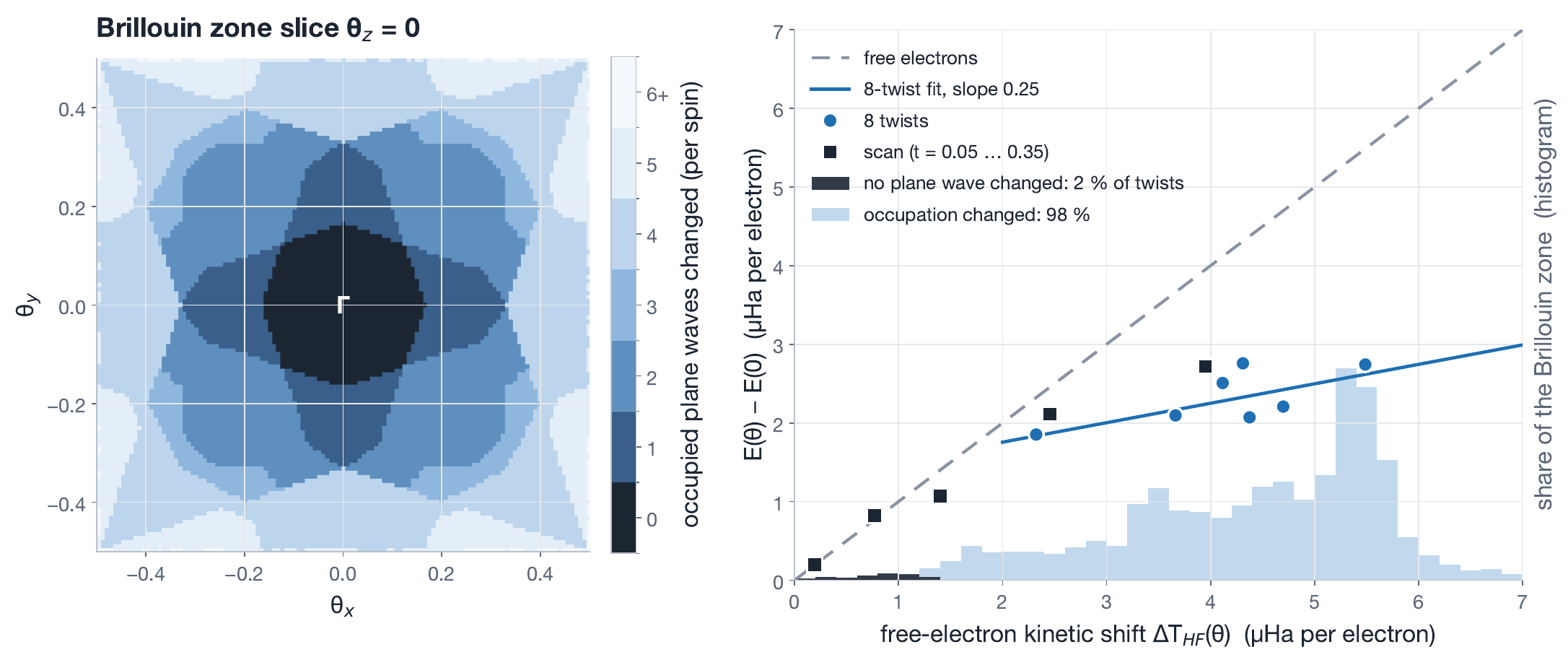}
  \caption{Twist response of the $N = 54$ fluid at $\rs = 100$. Left: slice $\theta_z = 0$ of the Brillouin zone of twists, colored by the number of occupied plane waves per spin that differ from those at $\Gamma$. In the dark region around $\Gamma$ (1.7\% of the zone in three dimensions) the occupation is unchanged. Right: energy of the twisted runs relative to the $\theta = 0$ control, $E(\boldsymbol\theta) - E(0)$, against the free-electron shift $\Delta\THF(\boldsymbol\theta)$. Circles: the 8 random twists of Table~\ref{tab:twists} and the fit of Eq.~\eqref{eq:twist_fit} (slope $0.25$). Squares: twists along $\boldsymbol\theta = t\,(1, 0.6, 0.3)$, $t = 0.05$--$0.35$. Dashed: free electrons. Histogram: distribution of $\Delta\THF$ over the zone ($6000$ random twists, dark: occupation unchanged). Small twists follow the free-electron line. Over most of the zone the response is about a quarter of the free-electron one.}
  \label{fig:twists}
\end{figure}

\paragraph*{Response to the twist.} Figure~\ref{fig:twists} (right) shows the twist shift against the free-electron shift $\Delta\THF(\boldsymbol\theta) = \THF(\boldsymbol\theta) - \THF(0)$, where $\THF(\boldsymbol\theta)$ is the kinetic energy per electron of the occupied plane waves at twist $\boldsymbol\theta$. For small twists, where the occupied plane waves are those of the $\Gamma$ point, our shift follows $\Delta\THF$, as it must by Galilean invariance. Once the twist changes the occupation, the response is much weaker than for free electrons. The eight twists follow
\begin{equation}
  E(\boldsymbol\theta) - E(0) = a\, \Delta\THF(\boldsymbol\theta) + c
  \label{eq:twist_fit}
\end{equation}
with $a = 0.28$, $0.25$ and $0.24$ at $\rs = 85$, $100$ and $105$, and a scatter of $0.2$--$0.3\uHae$ about the line. The slope depends on the cell ($a \approx 0.6$ at $N = 38$ and $0.8$ at $N = 114$ and $186$, Sec.~\ref{sec:cross}), so we use Eq.~\eqref{eq:twist_fit} only as an interpolation between the twists, not as a property of the bulk fluid.

\paragraph*{Twist average.} The twist average is the fitted line, Eq.~\eqref{eq:twist_fit}, evaluated at the zone average $\langle\Delta\THF\rangle_{\mathrm{BZ}}$, which we compute for free electrons from $2 \times 10^4$ random twists ($4.40\uHae$ at $N = 54$, $-1.64\uHae$ at $N = 114$ and $+0.74\uHae$ at $N = 186$, $\rs = 100$). This is the estimator of Eq.~(9) of Ref.~\cite{AzadiDrummond2022}, which fits the twisted energies linearly in the Hartree--Fock kinetic and exchange energies. We keep only the kinetic term. The line corrects the plain mean of the twists for the particular twists drawn. The three estimators (the line, the line with the exchange term, the plain mean) agree closely. At $\rs = 100$ the line places the twist average $2.35\uHae$ above the $\Gamma$ energy at $N = 54$ and $0.74\uHae$ below it at $N = 114$, against $2.29$ and $-0.79\uHae$ for the plain mean of the twists. Adding the exchange term changes the line estimate by less than $0.03\uHae$ at both sizes.

\begin{figure}[t]
  \centering
  \includegraphics[width=0.5\textwidth]{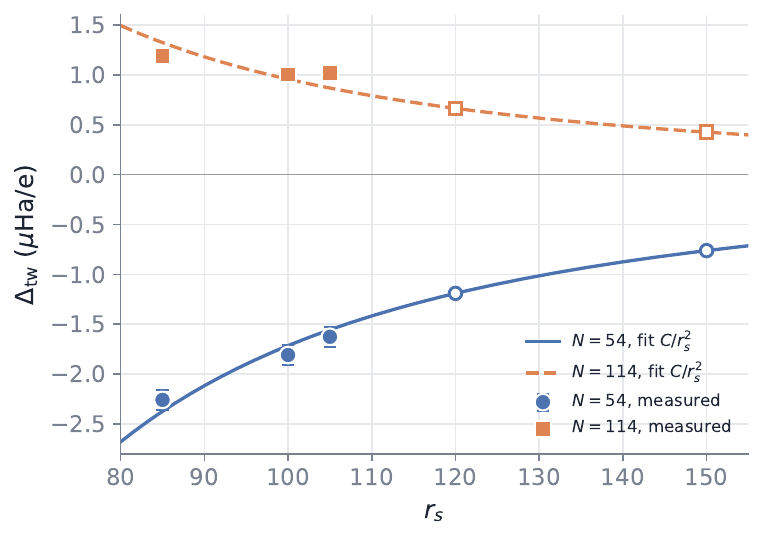}
  \caption{Fluid twist correction $\Delta_{\mathrm{tw}}$, Eq.~\eqref{eq:dtw}, against $\rs$, with the fits $C/\rs^2$: $N = 54$ (circles, $C = -1.71 \times 10^{4}\uHae$, i.e.\ $-1.71\uHae$ at $\rs = 100$) and $N = 114$ (squares, $C = +0.956 \times 10^{4}\uHae$). Error bars: the scatter of the twists about Eq.~\eqref{eq:twist_fit} divided by the square root of their number. Open symbols: the values used where no twists were run.}
  \label{fig:dtw}
\end{figure}

For free electrons, the twist average would lie $1.64\uHae$ below the $\Gamma$ energy at $N = 114$. The correlated fluid responds with only about half of that. The standard analytic correction subtracts the free-electron shell term, $\THF(0) - T_\infty$, from the $\Gamma$ energy. Relative to it, our twist average gives a fluid higher by
\begin{equation}
  \Delta_{\mathrm{tw}} = +1.19,\ +1.00,\ +1.02\uHae \qquad (\rs = 85,\ 100,\ 105).
  \label{eq:dtw}
\end{equation}
We describe these by $C/\rs^2$, like the shell term itself, and they follow it to within $0.2\uHae$, inside the twist entry of the error budget (Sec.~\ref{sec:errors}). At $\rs = 120$ and $150$ we use the fitted $C/\rs^2$, giving $+0.66$ and $+0.43\uHae$ (Fig.~\ref{fig:dtw}). These two values are extrapolated, not measured. They affect $\rsc$ only through the smooth fits of Sec.~\ref{sec:phase}: setting them to zero or doubling them moves the fitted crossing by $+0.3$ and $-0.3$. The linear interpolation between $\rs = 100$ and $105$, where the correction is measured, does not depend on them. At $N = 54$, where the free-electron twist average lies $4.40\uHae$ above the $\Gamma$ energy, the correction has the opposite sign: $\Delta_{\mathrm{tw}} = -2.26$, $-1.81$ and $-1.63\uHae$ at $\rs = 85$, $100$ and $105$, and $-1.19$ and $-0.76\uHae$ from its fit $C/\rs^2$ at $\rs = 120$ and $150$.

\subsection{Cross-check between the cells}
\label{sec:cross}
At $\rs = 100$ we twist-average the fluid in five simple-cubic cells, $N = 38$, $54$, $66$, $114$ and $186$. They sample the shell structure differently. The free-electron zone average $\langle\Delta\THF\rangle_{\mathrm{BZ}}$ is $+4.69$, $+4.40$, $+0.81$, $-1.64$ and $+0.74\uHae$, so the twist correction changes sign between the cells. The training protocols differ as well. At $N = 54$, $66$ and $114$ the control and the twisted runs start from the $\Gamma$ network and are trained for 3000 steps. At $N = 38$ (5000 steps) and $N = 186$ (2500 steps, since the start from $\Gamma$ is unstable there) they are trained from scratch. In every cell each twisted run is compared with a $\theta = 0$ control trained with the same protocol and the same number of steps, so the correction measures the effect of the twist alone.

In four cells the twisted energies follow $\Delta\THF$ more weakly than free electrons, with slopes $a = 0.62$, $0.25$, $0.83$ and $0.81$ ($N = 38$, $54$, $114$, $186$). The twists lie within $0.08\uHae$ of Eq.~\eqref{eq:twist_fit} at $N = 114$ and within $0.04\uHae$ at $N = 186$ (Table~\ref{tab:twistE_large}). The residuals show no curvature: a quadratic fit in $\Delta\THF$ changes the twist average by $0.05\uHae$ at $N = 114$, $0.01\uHae$ at $N = 54$ and $0.03\uHae$ at $N = 186$. Leaving out any one twist changes it by at most $0.07$ ($N = 114$), $0.06$ ($N = 54$) and $0.03\uHae$ ($N = 186$), well within the $0.3\uHae$ of the error budget. At $N = 66$, the cell of Ref.~\cite{Holzmann2020}, the twisted energies lie $0.05$--$0.45\uHae$ below the control although free electrons would rise by $0.8$--$1.2\uHae$, so the response does not follow $\Delta\THF$. These shifts reproduce with a second random seed, so this is not noise. Its twists have $\Delta\THF = 0.77$--$1.15\uHae$, close to the zone average of $0.81\uHae$, so the line and the plain mean of the twists give the same twist average ($-7681.72$ and $-7681.70\uHae$) whatever the slope.

With Eq.~\eqref{eq:twist_fit} as the estimator in every cell, the five cells give
\begin{equation}
  \Einf = -7679.14,\ -7679.75,\ -7681.72,\ -7679.94,\ -7679.28\uHae \qquad (N = 38,\ 54,\ 66,\ 114,\ 186),
  \label{eq:cross}
\end{equation}
all with $T = 3$ (with $T = 4$, as in Table~\ref{tab:energies}, the $N = 54$ value is $-7680.09\uHae$). At $N = 38$ the plain mean of the twists gives $-7679.60\uHae$. Its two replaced twists move the mean $\Delta\THF$ of the sample ($3.94\uHae$) away from the zone average ($4.69\uHae$), which the line corrects for. Although the $\wpl/2N$ terms of the cells differ by up to $18\uHae$ and their twist corrections differ in sign, four cells agree within $0.80\uHae$. $N = 66$ lies $1.8\uHae$ below the mean of the five.

Using all cells, we obtain
\begin{equation}
  \Einf = -7679.97\uHae \quad (\text{mean of } N = 38,\ 54,\ 66,\ 114,\ 186),
  \label{eq:cross5}
\end{equation}
with a standard deviation of $1.03\uHae$ between cells and a standard error of the mean of $0.46\uHae$. $N = 114$ lies $0.03\uHae$ above the mean. A free fit through the five cells gives $b = 0.99 \times (-\wpl/2)$ (Table~\ref{tab:estimators}). The cell-to-cell scatter of the twist-averaged fluid, up to $1.8\uHae$ for a single cell, is therefore the leading finite-size uncertainty beyond $\wpl/2N$, and an extrapolation from one cell, as in Ref.~\cite{Holzmann2020}, can be off by this much. We include it in the error budget (Sec.~\ref{sec:errors}). We do not know why $N = 66$ departs from the other cells. Excluding it raises the fluid by $0.44\uHae$, to $-7679.53\uHae$, and lowers $\rsc$ by about $1.2$ ($1.4$ with the DMC correction). Treating the full scatter between cells, $1.03\uHae$, as systematic instead of its standard error widens the band to about $\pm 3$ in $\rs$ ($\pm 4$ with the DMC correction).

\paragraph*{Choice of extrapolation.} If the size dependence beyond the shell effect is the plasmon term alone, the way the infinite-system energy is extracted from a set of cells should not matter. We compare three estimators: (i) the free fit $E_N = \Einf + b/N$, (ii) the same fit with the slope fixed at $b = -\wpl/2$, i.e.\ the mean of $E_N + \wpl/2N$ over the cells, and (iii) the largest cell alone, $E_N + \wpl/2N$. Table~\ref{tab:estimators} lists the results at $\rs = 100$. For our fluid ($N = 38$--$186$) and crystal the three estimators agree within $0.85$ and $0.86\uHae$ ($0.32\uHae$ without the smallest crystal cell, $N = 16$), consistent with free slopes within $3\%$ of $-\wpl/2$. The main result uses estimator (iii) for the crystal, the largest cell, $N = 128$, which carries the smallest correction, and estimator (ii) for the fluid, the mean of the five cells, since single fluid cells scatter by up to $1.8\uHae$ about it.

\begin{table}[htb]
  \caption{Infinite-system energy at $\rs = 100$ ($\uHae$) from three estimators: the free fit $E_N = \Einf + b/N$, the fit with $b = -\wpl/2$ fixed, and the largest cell plus $\wpl/2N$. All cells with $T = 3$: the fluid twist-averaged, the crystal at the $\Gamma$ point (at $N = 54$ the $T = 3$ value, while Table~\ref{tab:energies} lists the lower of $T = 3$ and $T = 4$).}
  \label{tab:estimators}
  \centering
  \begin{tabular}{llccccc}
    \toprule
    & cells, $N$ & $b / (-\wpl/2)$ & free fit & $b = -\wpl/2$ & largest cell & spread \\
    \midrule
    fluid & sc, 38, 54, 66, 114, 186 & 0.99 & $-7680.13$ & $-7679.97$ & $-7679.28$ & 0.85 \\
    crystal & sc, 16, 54, 128 & 1.03 & $-7679.85$ & $-7680.71$ & $-7680.10$ & 0.86 \\
    \bottomrule
  \end{tabular}
\end{table}

\section{Phase diagram}
\label{sec:phase}
The main result uses the crystal at $N = 128$ and the twist-averaged fluid at $N = 114$, each with the leading-order correction of Eq.~\eqref{eq:plasmon}: $\Einf = E_{128} + \wpl/256$ and $\Einf = E_\Gamma + (E_{\mathrm{TA}} - E_\Gamma) + \wpl/228$ (see Table~\ref{tab:large}). The $N = 54$ route of Sec.~\ref{sec:fs} serves as the cross-check (see Table~\ref{tab:energies}). At $\rs = 100$ we take the fluid as the mean of the five cells of Eq.~\eqref{eq:cross5}, $0.03\uHae$ below $N = 114$, and apply the same offset at the other densities, where only $N = 114$ is computed. For the DMC-corrected crossing both phases are corrected by fixed-phase DMC (Sec.~\ref{sec:dmc}) at $\rs = 100$ and $105$, where the correction is measured: the fluid by $-1.25$ ($N = 114$) and $-1.16\uHae$ ($N = 54$ plus the measured transfer to $N = 114$), the crystal by $-0.78$ ($N = 128$) and $-0.74\uHae$ ($N = 54$ plus the measured transfer to $N = 128$). The corrected crystal--fluid difference is $+0.34$ at $\rs = 100$ and $-1.21\uHae$ at $105$. We fit the variational energy of each phase with $E(\rs) = a/\rs + b/\rs^{3/2} + c/\rs^2$ (residuals below $0.3\uHae$). The transition lies at
\begin{equation}
  \rsc = 101.1 \pm 2.1 \qquad (\text{with DMC}), \qquad \rsc = 99.8^{+2.0}_{-1.9} \qquad (\text{variational}),
  \label{eq:rsc}
\end{equation}
from the cells $N = 128$ and $114$. With DMC we interpolate linearly between $\rs = 100$ and $105$, so the densities outside this interval, where the correction is not measured, do not enter (the fit with the nearer correction at every density gives $101.0$). The variational value is the crossing of the fits, with the uncertainty propagated through them (Sec.~\ref{sec:errors}). Linear interpolation gives $99.7$, and the variational $N = 54$ route gives $100.0$.

\begin{table}[htb]
    \caption{Energies per electron ($\uHae$) of the cells of the main result. Crystal: $N = 128$, $\Gamma$ point, $\Einf = E_{128} + \wpl/256$. Fluid: $N = 114$, $\theta = 0$ control $E_\Gamma$, twist-average shift $E_{\mathrm{TA}} - E_\Gamma$ (measured at $\rs = 85$, $100$ and $105$, $^*$from the fit $C/\rs^2$ through them, Fig.~\ref{fig:dtw}), and $\Einf = E_{\mathrm{TA}} + \wpl/228$. Variational energies. The main result lowers the fluid by a further $0.03\uHae$ to the mean of five cells (Sec.~\ref{sec:cross}) and corrects both phases by fixed-phase DMC (Sec.~\ref{sec:dmc}).}
  \label{tab:large}
  \centering
  \begin{tabular}{r cc ccc c}
    \toprule
    & \multicolumn{2}{c}{crystal} & \multicolumn{3}{c}{fluid} & \\
    \cmidrule(lr){2-3} \cmidrule(lr){4-6}
    $\rs$ & $E_{128}$ & $\Einf$ & $E_\Gamma$ & $E_{\mathrm{TA}} - E_\Gamma$ & $\Einf$ & crystal $-$ fluid \\
    \midrule
    85  & $-8925.58$ & $-8916.95$ & $-8932.98$ & $-1.22$ & $-8924.50$ & $+7.55$ \\
    100 & $-7686.86$ & $-7680.10$ & $-7686.80$ & $-0.74$ & $-7679.94$ & $-0.16$ \\
    105 & $-7348.30$ & $-7342.01$ & $-7346.86$ & $-0.56$ & $-7340.35$ & $-1.66$ \\
    120 & $-6493.64$ & $-6488.49$ & $-6487.82$ & $-0.54^*$ & $-6482.58$ & $-5.91$ \\
    150 & $-5273.62$ & $-5269.94$ & $-5264.23$ & $-0.35^*$ & $-5260.45$ & $-9.49$ \\
    \bottomrule
  \end{tabular}
\end{table}

\paragraph*{No coexistence region.} In jellium the neutralizing background is rigid, so the density cannot separate into regions of different density without a macroscopic electrostatic energy. The transition therefore occurs at fixed density, as a crossing of the two energies, with a kink in $E(\rs)$ and no coexistence region. A Maxwell construction would not apply in any case: at these densities $E(v)$, $v = 4\pi\rs^3/3$, is concave (negative compressibility of the electron gas at low density), so a common tangent would give an upper envelope and would place the fluid at the lower density. The first-order character rests on the kink in $E(\rs)$, the jump of the kinetic energy and the Bragg peak below.

\paragraph*{Kinetic energy and order parameter.} By the virial theorem for the Coulomb interaction, the kinetic and potential energies per electron are $T = -E - \rs\, dE/d\rs$ and $V = 2E + \rs\, dE/d\rs$. With the fit $E(\rs) = a/\rs + b/\rs^{3/2} + c/\rs^2$ of each phase, $T = b/(2\rs^{3/2}) + c/\rs^2$. With the DMC correction, at the crossing of the corrected fits, $\rs = 101.0$, this gives $T = 556.0\uHae$ for the fluid and $594.0\uHae$ for the crystal, a jump of $+38.1\uHae$ ($6.8\%$), and $V$ jumps by the opposite amount since $E$ is continuous. Adding a fourth term $d/\rs^{5/2}$ to the fit, or leaving out any one of the five densities, gives jumps between $37.3$ and $40.7\uHae$. For the variational energies the jump at $\rsc = 99.8$ is about $+39\uHae$ ($6.9\%$). The order parameter of the crystal is the Bragg peak of the static structure factor, $S(\mathbf{G})/N = \langle|\rho_{\mathbf{G}}|^2\rangle/N^2$ with $\rho_{\mathbf{G}} = \sum_i e^{i\mathbf{G}\cdot\mathbf{r}_i}$, averaged over the twelve bcc $(110)$ reciprocal-lattice vectors and over the inference configurations. For the fluid we use the vectors of the crystal in the same $N = 54$ cell. Table~\ref{tab:bragg} lists the values. In the crystal $S(\mathbf{G})/N$ grows with $\rs$ and depends only weakly on $N$, while in the fluid it is of order $1/N$, so it vanishes in the thermodynamic limit.

\begin{table}[htb]
  \caption{Bragg peak $S(\mathbf{G})/N$ at the bcc $(110)$ vectors. Statistical errors are below $10^{-3}$.}
  \label{tab:bragg}
  \centering
  \begin{tabular}{l ccccc}
    \toprule
    $\rs$ & 85 & 100 & 105 & 120 & 150 \\
    \midrule
    crystal, $N = 54$  & 0.083 & 0.136 & 0.150 & 0.184 & 0.235 \\
    crystal, $N = 128$ & 0.077 & 0.120 & 0.134 & 0.163 & 0.218 \\
    fluid, $N = 54$    & 0.025 & 0.026 & 0.026 & 0.027 & 0.029 \\
    \bottomrule
  \end{tabular}
\end{table}

\paragraph*{Spin polarization.} We also compute the fully polarized fluid ($\zeta = 1$) in simple-cubic cells with $N = 57$ and $93$. At $\rs = 100$ we twist-average both cells, with the eight twists of Table~\ref{tab:twists} at $N = 57$ and twists 1, 2, 5 and 6 at $N = 93$, each against an equal-training $\theta = 0$ control (mixing matrix $C$ reset at each twist). At $N = 93$ the twists and the control are trained from scratch. At $\rs = 85$ and $120$ we use the analytic correction for the polarization of each cell (free-electron shell term and $\wpl/2N$). At $\rs = 100$ the fully polarized fluid lies above the paramagnetic fluid (mean of five cells) by $1.36\uHae$ ($N = 57$) and $3.05\uHae$ ($N = 93$), against $1.2$ and $2.2\uHae$ with the analytic correction. The two cells differ by $1.7\uHae$, more than the paramagnetic cells other than $N = 66$, and at $N = 93$ the twisted energies rise faster than the free-electron shift (slope $1.6$ in Eq.~\eqref{eq:twist_fit}). We take the spread of the two cells as the uncertainty of the polarized fluid (Fig.~1 of the main text). At $\rs = 85$ the fully polarized fluid lies $4.6$--$4.8\uHae$ above. As in Refs.~\cite{AzadiDrummond2022, Holzmann2020} we find no density range in which the fully polarized fluid is stable. Holzmann and Moroni find $E(\zeta = 1) - E(0) = 3.05(9)\uHae$ at $\rs = 100$ (DMC, zero-variance extrapolation, twist-averaged $N = 66$)~\cite{Holzmann2020}, in agreement with our $N = 93$ cell. Their grid of partial polarizations shows the fluid paramagnetic at $\rs = 100$ and at most on the verge of polarization at $\rs = 120$. With crystallization at $\rsc = 101 \pm 2$, the crystal forms before any itinerant magnetism.

\section{Fixed-phase diffusion Monte Carlo}
\label{sec:dmc}
The trained networks are complex, so we correct them by fixed-phase DMC~\cite{Ortiz1993}. The walkers diffuse and branch with the guiding function $|\Psi|$, the drift $\nabla\log|\Psi|$ and the local energy $\mathrm{Re}\,(H\Psi/\Psi)$, which contains the kinetic energy of the phase, $\tfrac12|\nabla\varphi|^2$. The phase $\varphi$ of the network is kept fixed. The fixed-phase energy is a variational upper bound that removes the error of the amplitude, and for a real trial function it reduces to fixed-node DMC. We use a drift-diffusion move with Metropolis acceptance whose drift is limited per electron as in Ref.~\cite{Umrigar1993}, branching with the energy cutoff of Ref.~\cite{Zen2016} in Hartree units, and population control. The walkers start from the final walkers of the training. The first $500$ steps sample $|\Psi|^2$ with the same move (no branching), followed by $10^4\,\mathrm{Ha}^{-1}$ of imaginary time for equilibration and $3\times10^4\,\mathrm{Ha}^{-1}$ for production ($1000$ and $3000$ steps at $\tau = 10\,\mathrm{Ha}^{-1}$). We quote the mixed estimator with a reblocked error. The $|\Psi|^2$ phase reproduces the production VMC energies within $0.15\uHae$, which checks the move and the local energy. Table~\ref{tab:dmc} lists the results.

\begin{table}[htb]
  \caption{Fixed-phase DMC at $\rs = 100$ (rows marked $\rs = 105$ at that density), $\Gamma$ point, energies per electron ($\uHae$). VMC: production inference of the trial network. Gain: VMC $-$ DMC. $\tau$ in $\mathrm{Ha}^{-1}$.}
  \label{tab:dmc}
  \centering
  \footnotesize
  \begin{tabular}{l l c c c c}
    \toprule
    cell & trial & walkers, $\tau$ & VMC & DMC & gain \\
    \midrule
    fluid $N = 54$ & $T = 3$ & $512$, $10$ & $-7698.15$ & $-7699.30(4)$ & $1.15(5)$ \\
    & & $1024$, $5$ & & $-7699.32(3)$ & $1.17(4)$ \\
    & $T = 4$ & $512$, $10$ & $-7698.47$ & $-7699.47(6)$ & $1.00(6)$ \\
    $\rs = 105$ & $T = 3$ & $512$, $10$ & $-7356.87$ & $-7357.93(3)$ & $1.06(3)$ \\
    crystal $N = 54$ & $T = 3$ & $512$, $10$ & $-7696.37$ & $-7696.81(2)$ & $0.44(2)$ \\
    & & $1024$, $5$ & & $-7696.80(3)$ & $0.43(3)$ \\
    & $T = 4$ & $512$, $10$ & $-7696.57$ & $-7696.92(3)$ & $0.35(3)$ \\
    $\rs = 105$ & $T = 3$ & $512$, $10$ & $-7357.26$ & $-7357.66(5)$ & $0.40(5)$ \\
    fluid $N = 114$ & $T = 3$ & $512$, $10$ & $-7686.80$ & $-7688.05(4)$ & $1.25(4)$ \\
    crystal $N = 128$ & $T = 3$ & $512$, $10$ & $-7686.86$ & $-7687.64(2)$ & $0.78(3)$ \\
    \bottomrule
  \end{tabular}
\end{table}

\begin{figure}[htb]
  \centering
  \includegraphics[width=\columnwidth]{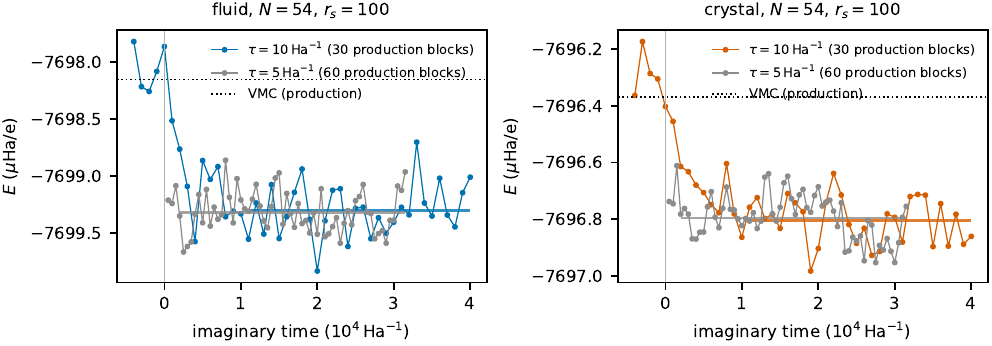}
  \caption{Fixed-phase DMC block energies (100 steps each) against imaginary time, $N = 54$, $\rs = 100$, $T = 3$ trial, for $\tau = 10\,\mathrm{Ha}^{-1}$ ($512$ walkers) and $\tau = 5\,\mathrm{Ha}^{-1}$ ($1024$ walkers). Negative times: $|\Psi|^2$ sampling with the DMC move. Dotted: production VMC of the trial network. Horizontal bars: production averages.}
  \label{fig:dmc_trace}
\end{figure}

At $N = 54$ and $\rs = 100$ the fluid gains $1.15(5)\uHae$ and the crystal $0.44(2)\uHae$, so the correction lowers the fluid by $0.71(5)\uHae$ more than the crystal. Three checks change this difference by less than $0.1\uHae$. \emph{Time step and population:} halving the time step and doubling the population change neither gain by more than $0.02\uHae$ (acceptance $0.988$ at $\tau = 10$ and $0.996$ at $\tau = 5\,\mathrm{Ha}^{-1}$), and both runs relax to the same plateau within about $10^4\,\mathrm{Ha}^{-1}$ of imaginary time, after which we average (Fig.~\ref{fig:dmc_trace}). \emph{Density:} at $\rs = 105$ the difference is $0.66(6)\uHae$, the same at both ends of the interval that contains the crossing. \emph{Trial network:} with the deeper $T = 4$ networks as trial functions, the DMC energies lie a further $0.17(7)\uHae$ (fluid) and $0.11(4)\uHae$ (crystal) below those with $T = 3$, so their difference changes by only $-0.06(8)\uHae$. We take $0.1\uHae$ for this trial dependence in the error budget, where it replaces the network-depth and training-convergence entries of the variational budget.

In the main cells the fluid gains $1.25(4)\uHae$ ($N = 114$), $0.10\uHae$ more than at $N = 54$, and the crystal $0.78(3)\uHae$ ($N = 128$), $0.34\uHae$ more. The $|\Psi|^2$ phase of the $N = 128$ run reproduces its VMC energy within $0.03\uHae$. We apply these size offsets at both densities, so the gains at $\rs = 105$ are $1.16\uHae$ (fluid) and $0.74\uHae$ (crystal). In the main cells the fluid thus gains $0.47\uHae$ more than the crystal. With $\wpl/2N$ added, the DMC energies of the crystal at $\rs = 100$ are $-7680.77\uHae$ ($N = 54$) and $-7680.87\uHae$ ($N = 128$). The size trend of the variational crystal, from $-7680.36$ ($T = 3$) to $-7680.10\uHae$, thus comes from its variational accuracy, which falls with $N$ (Table~\ref{tab:sigma}), rather than from finite size.

\begin{figure}[htb]
  \centering
  \includegraphics[width=\columnwidth]{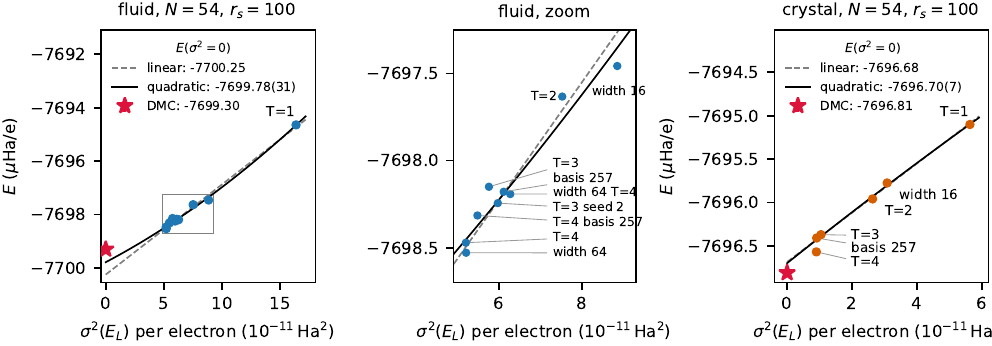}
  \caption{Variational energy against the local-energy variance per electron for networks of different depth, width and basis ($N = 54$, $\rs = 100$, $\Gamma$). Middle: the fluid networks near $\sigma^2 = 5$--$9 \times 10^{-11}\,\mathrm{Ha}^2$ (box in the left panel). Dashed: linear, solid: quadratic fit, both weighted by the statistical errors. Star: fixed-phase DMC with the $T = 3$ network as trial. The intercepts are given in the legends ($\uHae$).}
  \label{fig:zv}
\end{figure}

\paragraph*{Zero-variance extrapolation across networks.} As an independent check, we extrapolate the variational energy to zero local-energy variance across networks of different quality in the same cell, as in Ref.~\cite{Holzmann2020}: depth $T = 1$ to $4$, width $16$ and $32$ (fluid also $64$), basis $123$ and $257$ plane waves, and for the fluid a second seed at $T = 3$, all at $N = 54$ and $\rs = 100$ (Fig.~\ref{fig:zv}). Their variances span a factor of three (fluid) and six (crystal), over which the energy is not linear in the variance. A quadratic fit, weighted by the statistical errors, places the zero-variance energy $1.63(31)\uHae$ (fluid) and $0.33(7)\uHae$ (crystal) below the $T = 3$ network, within $1.6$ standard deviations of the DMC gains, $1.15(5)$ and $0.44(2)\uHae$. A linear fit gives $2.1$ and $0.31\uHae$.

The networks differ in more than their variance, so they scatter about the fit by more than their statistical errors ($\chi^2/\mathrm{dof} = 57$ and $86$). We therefore scale the errors of the intercepts by $\sqrt{\chi^2/\mathrm{dof}}$, and a bootstrap gives the same. Leaving out any one network gives corrections of $1.35$--$2.2\uHae$ for the fluid, and $3.1\uHae$ without $T = 1$, which sets the curvature, and $0.2$--$0.45\uHae$ for the crystal. Two fluid networks at $T = 3$ with different seeds differ by $0.09\uHae$. An earlier fluid $T = 2$ network, trained with clipped local energies and with a variance that a few outlying walkers inflate fivefold, is replaced by one trained without clipping.

Zero variance estimates the full error of the trial function, and fixed-phase DMC only that of its amplitude. Their difference, $0.5(3)\uHae$ for the fluid and $-0.1(1)\uHae$ for the crystal, estimates the error of the phase at this density. In the crystal--fluid difference it is at most about $0.6\uHae$, which would favor the fluid and raise $\rsc$ by about $2$.

\section{Error budget}
\label{sec:errors}
Table~\ref{tab:budget} lists the contributions to the uncertainty of the crystal--fluid energy difference near the crossing. They are estimates of systematic effects, not standard errors, and the resulting band is not a rigorous bound on the exact transition. We propagate each band through the crossing by shifting the crystal--fluid difference (the fits for the variational value, the interpolation for DMC, Sec.~\ref{sec:phase}) by its $\pm$ total. For the variational energies the total is $0.76\uHae$ and gives $\rsc = 99.8^{+2.0}_{-1.9}$. With the DMC correction, the network-depth and training-convergence entries are replaced by the dependence of the DMC energy on the trial network, the total is $0.64\uHae$, and with the slope of the corrected difference between $\rs = 100$ and $105$, $0.31\uHae$ per unit $\rs$, $\rsc = 101.1 \pm 2.1$. Statistical errors of the inference energies are below $0.05\uHae$ and negligible.

\begin{table}[htb]
  \caption{Error budget of the crystal--fluid energy difference near $\rsc$, in $\uHae$. The entries are estimates of systematic uncertainties. Statistical errors of the energies are below $0.05\uHae$ and are not listed. Effects outside the band, the canonical twist residual and the remaining fixed-phase error, are discussed in the text.}
  \label{tab:budget}
  \centering
  \small\setlength{\tabcolsep}{4pt}
  \begin{tabular}{lccl}
    \toprule
    source & VMC & DMC & basis \\
    \midrule
    fluid twist correction & 0.3 & 0.3 & twist scatter about Eq.~\eqref{eq:twist_fit}, estimators within $0.06$ \\
    crystal size extrapolation & 0.3 & 0.3 & $1/N$ vs.\ $N^{-4/3}$ fits differ by 0.10--0.24 \\
    fluid cell-to-cell & 0.46 & 0.46 & s.e.\ of the five-cell mean ($N = 38$--$186$), s.d.\ $1.03$ (Sec.~\ref{sec:cross}) \\
    network depth & 0.3 & -- & $T = 3 \to 4$: fluid $-0.3$ to $-0.6$, crystal $-0.1$ to $-0.2$ ($N = 54$) \\
    training convergence & 0.3 & -- & remaining drift $\le 0.1$ per 250 steps at the end of training \\
    DMC statistics and time step & -- & 0.06 & $\tau = 10$, $5\,\mathrm{Ha}^{-1}$, $512$, $1024$ walkers (Sec.~\ref{sec:dmc}) \\
    DMC trial dependence & -- & 0.1 & $T = 4$ trial changes the difference by $-0.06(8)$ \\
    \midrule
    total (quadrature) & 0.76 & 0.64 & \\
    \bottomrule
  \end{tabular}
\end{table}

Two effects are not in the band. (i) The canonical twist-average residual, not subtracted (Sec.~\ref{sec:fluid}), is one-sided: $+0.3$ in $\rsc$ if it were subtracted ($N = 114$). (ii) The remaining error of the fixed phase. Fixed-phase DMC is variational for each phase, so it is not one-sided in the difference. With the deeper $T = 4$ networks as trial functions, the DMC crystal--fluid difference changes by only $-0.06(8)\uHae$ (Sec.~\ref{sec:dmc}). The zero-variance extrapolation across networks, which estimates the full error of the trial function, agrees with DMC within $1.6$ standard deviations and estimates it at about $0.6\uHae$ in the difference, which would raise $\rsc$ by about $2$ (Sec.~\ref{sec:dmc}). The size dependence of the fluid beyond $\wpl/2N$ enters the band through the scatter of the five cells (Sec.~\ref{sec:cross}). Single cells lie between $1.75\uHae$ below ($N = 66$) and $0.83\uHae$ above ($N = 38$) their mean. Used alone, with the slope $0.31\uHae$ per unit $\rs$ of the DMC difference, they would move $\rsc$ by about $+6$ and $-3$.

\section{Comparison with earlier calculations}
\label{sec:comparison}
Table~\ref{tab:fcc} lists our energies in the cells of earlier calculations.

\paragraph*{AD22.} In the fcc cells of Ref.~\cite{AzadiDrummond2022} our paramagnetic fluid at $\rs = 100$ lies $7.0\uHae$ ($N = 130$) and $6.5\uHae$ ($N = 226$) below their backflow DMC, so the gap does not close with cell size. At $\rs = 30$ it is $47\uHae$. Their extrapolation from $N = 130$--$274$ adds about $2\uHae$, and in the thermodynamic limit their fluid lies $9.8\uHae$ above ours ($11.0\uHae$ above our DMC-corrected fluid) and their crystal $3.2\uHae$ ($4.0\uHae$ with DMC). Their crystal--fluid difference at $\rs = 100$ is $-6.7\uHae$, against our $-0.1\uHae$ ($+0.3\uHae$ with DMC).

\paragraph*{HM20.} Ref.~\cite{Holzmann2020} uses the crystal of Ref.~\cite{Drummond2004}, which in its primitive bcc cell ($N = 64$) lies $2.1\uHae$ above ours. Its thermodynamic limit lies $3.6\uHae$ above ours, because the extrapolation from primitive cells ($N = 64$, $216$, $512$) has $1.45$ times the plasmon slope. Primitive cells carry a larger shape-dependent term (Sec.~\ref{sec:crystal}), and our own $N = 64$ crystal corresponds to an effective slope of $1.33$, so this steeper slope is largely legitimate. The same-cell gap, $2.1\uHae$, bounds the error of their wave function from below, and the remaining $1.5\uHae$ is the excess of their slope over the $1.33$ of our own $N = 64$ crystal. Because the bosonic ground state lies below ours, the bosonic bound of Ref.~\cite{Holzmann2020} is at least $2.1\uHae$ in this cell and does not exclude a nodal error of this size. Their fluid, extrapolated to zero variance in one twist-averaged cell, $N = 66$, with a size correction $1.0\uHae$ smaller than $\wpl/2N$, lies $2.5\uHae$ below our thermodynamic limit ($1.3\uHae$ below our DMC-corrected fluid). In that cell our variational fluid lies $1.4\uHae$ below their backflow DMC and $0.25\uHae$ below their zero-variance estimate, and of our five cells it is the lowest, $1.8\uHae$ below the five-cell mean (Sec.~\ref{sec:cross}). Their fluid offset is therefore a property of this cell. Used alone, it would raise $\rsc$ by about $6$.

\paragraph*{L26.} In the 36-electron cell of Ref.~\cite{Liu2026}, whose fluid and crystal energies (their Supplemental Table~5) cross near $\rs = 86.9$, our fluid and crystal lie $3.4$ and $2.8\uHae$ lower at $\rs = 87$, and the crossing in this cell moves to $\rs \approx 88$. A crossing in one small cell does not determine $\rsc$, however. The plasmon term cancels between the phases, but the shell term of the fluid does not. $N = 36$ is an open shell in this cell, and the free-electron shell term raises the fluid by $7.2\uHae$ at $\rs = 87$, more than ten times the crystal--fluid difference in this cell ($0.6\uHae$).

\section{Tables of energies}
\label{sec:tables}
Table~\ref{tab:energies} lists the energies the phase diagram is built from, and Table~\ref{tab:fcc} the comparison with earlier calculations in their own cells (the cells behind the same-cell entries of Table~I of the main text). All energies are VMC inference energies per electron, in $\uHae$, with the Ewald interaction at the $\Gamma$ point unless stated. Statistical errors (running averages at the end of inference) are below $0.01\uHae$ for every entry.

\begin{table*}[htb]
  \caption{Energies per electron ($\uHae$) of every cell, $\Gamma$ point, with $T = 3$ and, where computed, $T = 4$ message-passing steps. $\Einf$ from the lower of the two. Crystal (antiferromagnetic bcc): $\Einf = E_N + \wpl/2N$. Fluid (paramagnetic): $N = 54$ at $\Gamma$, $N = 38$, $66$, $114$ and $186$ the $\theta = 0$ controls ($N = 38$ trained from scratch, Table~\ref{tab:twistE38}). $\Einf$ is the energy with the analytic shell correction, $\wpl/2N$, and the twist correction $\Delta_{\mathrm{tw}}$ of Eq.~\eqref{eq:dtw} relative to the analytic shell term ($N = 54$ at $\rs = 120$, $150$: $C/\rs^2$). At $N = 114$ $\Delta_{\mathrm{tw}}$ is positive: the free-electron twist shift is negative there, and the correlated fluid follows only part of it. $^*$From the fit $C/\rs^2$ through the measured values at $\rs = 85$, $100$ and $105$ (Fig.~\ref{fig:dtw}). $N = 186$: the $\theta = 0$ control trained from scratch (evaluated at step 2200, Table~\ref{tab:twistE_large}), with the twist average of twists 1, 2, 5 and 7.}

  \label{tab:energies}
  \centering
  \begin{minipage}[t]{0.42\textwidth}
  \centering
  \begin{tabular}[t]{rr ccc}
    \multicolumn{5}{c}{crystal} \\
    \toprule
    $\rs$ & $N$ & $T = 3$ & $T = 4$ & $\Einf$ \\
    \midrule
    85  & 16  & $-8985.06$ & --         & $-8915.99$ \\
        & 54  & $-8937.68$ & $-8937.74$ & $-8917.27$ \\
        & 128 & $-8925.58$ & --         & $-8916.95$ \\ \addlinespace
    100 & 16  & $-7735.79$ & --         & $-7681.67$ \\
        & 54  & $-7696.40$ & $-7696.57$ & $-7680.53$ \\
        & 128 & $-7686.86$ & --         & $-7680.10$ \\ \addlinespace
    105 & 16  & $-7394.27$ & --         & $-7343.97$ \\
        & 54  & $-7357.26$ & $-7357.37$ & $-7342.47$ \\
        & 128 & $-7348.30$ & --         & $-7342.01$ \\ \addlinespace
    120 & 16  & $-6531.72$ & --         & $-6490.55$ \\
        & 54  & $-6500.76$ & --         & $-6488.56$ \\
        & 128 & $-6493.64$ & --         & $-6488.49$ \\ \addlinespace
    150 & 16  & $-5301.71$ & --         & $-5272.25$ \\
        & 54  & $-5278.90$ & --         & $-5270.17$ \\
        & 128 & $-5273.62$ & --         & $-5269.94$ \\
    \bottomrule
  \end{tabular}
  \end{minipage}\hfill
  \begin{minipage}[t]{0.54\textwidth}
  \centering
  \begin{tabular}[t]{rr cccc}
    \multicolumn{6}{c}{fluid} \\
    \toprule
    $\rs$ & $N$ & $T = 3$ & $T = 4$ & $\Delta_{\mathrm{tw}}$ & $\Einf$ \\
    \midrule
    85  & 54  & $-8947.99$ & $-8948.29$ & $-2.26$    & $-8924.33$ \\
        & 114 & $-8932.98$ & --         & $+1.19$    & $-8924.50$ \\ \addlinespace
    100 & 38  & $-7704.20$ & --         & $-2.11$    & $-7679.14$ \\
        & 54  & $-7698.13$ & $-7698.47$ & $-1.81$    & $-7680.09$ \\
        & 66  & $-7694.59$ & --         & $-0.81$    & $-7681.72$ \\
        & 114 & $-7686.80$ & --         & $+1.00$    & $-7679.94$ \\
        & 186 & $-7684.14$ & --         & $-0.50$    & $-7679.28$ \\ \addlinespace
    105 & 54  & $-7356.87$ & $-7357.43$ & $-1.63$    & $-7340.39$ \\
        & 114 & $-7346.86$ & --         & $+1.02$    & $-7340.35$ \\ \addlinespace
    120 & 54  & $-6495.81$ & $-6496.01$ & $-1.19$    & $-6482.12$ \\
        & 114 & $-6487.82$ & --         & $+0.66^*$  & $-6482.58$ \\ \addlinespace
    150 & 54  & $-5269.61$ & --         & $-0.76$    & $-5259.80$ \\
        & 114 & $-5264.23$ & --         & $+0.43^*$  & $-5260.45$ \\
    \bottomrule
  \end{tabular}
  \end{minipage}
\end{table*}

\begin{table*}[htb]
  \caption{Same-cell comparison with earlier calculations: energies per electron ($\uHae$) and variance of the total local energy, $\sigma^2$ ($10^{-6}\,\mathrm{Ha}^2$), in the cells of Refs.~\cite{AzadiDrummond2022} (AD22, fcc, $\Gamma$ point, Slater--Jastrow--backflow, SJB, their Supplemental Table~VI), \cite{Drummond2004} (D04, primitive bcc, Slater--Jastrow with Gaussian orbitals), \cite{Holzmann2020} (HM20, simple cubic, twist-averaged, backflow BF4. Variances given only relative to their Slater--Jastrow function) and \cite{Liu2026} (L26, rectangular $3{:}3{:}2$ cell, $\Gamma$ point, message-passing neural network, their Tables IV and V). $\Delta$ = ours $-$ their lowest variational or DMC energy. $^a$Finite time step. $^b$Zero time step (AD22: from their Tables IV and VI). $^c$Time step with an estimated bias of $10^{-7}$\,Ry. $^d$Extrapolated to zero variance, not an upper bound. $^e$8 twists. $\sigma^2$ the mean over the twisted runs. Divided by $N$, $\sigma^2$ gives the variance per electron $v$ of Table~\ref{tab:sigma}.}
  \label{tab:fcc}\label{tab:samecell_sm}
  \centering
  \setlength{\tabcolsep}{5pt}\renewcommand{\arraystretch}{1.15}
  \begin{tabular}{l c l c c c c c c}
    \toprule
    cell, phase & $\rs$ & ref. & their VMC & their DMC & their $\sigma^2$ & ours & our $\sigma^2$ & $\Delta$ \\
    \midrule
    fcc $N = 130$, fluid   & 30  & AD22 & $-22599.9$ & $-22654.1^a$ & $234$ & $-22700.67$ & $17.1$ & $-46.6$ \\
    fcc $N = 130$, fluid   & 100 & AD22 & $-7643.4$  & $-7679.14^a$, $-7679.8^b$ & $11.9$ & $-7686.80$ & $0.595$ & $-7.0$ \\
    fcc $N = 226$, fluid   & 100 & AD22 & $-7637.5$  & $-7675.5^a$  & $19.4$ & $-7682.02$ & $1.23$ & $-6.5$ \\
    bcc $N = 64$, crystal  & 100 & D04  & --         & $-7696.1^b$  & --     & $-7698.16$ & $0.041$ & $-2.1$ \\
    sc $N = 66$, fluid     & 100 & HM20 & $-7690.95$ & $-7693.42^c$, $-7694.57^d$ & -- & $-7694.82^e$ & $0.197$ & $-1.4$, $-0.25^d$ \\
    rect.\ $N = 36$, fluid   & 87  & L26  & $-8752.91$ & --           & --     & $-8756.35$ & $0.186$ & $-3.4$ \\
    rect.\ $N = 36$, crystal & 87  & L26  & $-8753.02$ & --           & --     & $-8755.79$ & $0.030$ & $-2.8$ \\
    rect.\ $N = 36$, fluid   & 100 & L26  & $-7692.87$ & --           & --     & $-7697.00$ & $0.119$ & $-4.1$ \\
    \bottomrule
  \end{tabular}
\end{table*}

Tables~\ref{tab:twistE}, \ref{tab:twistE_large} and \ref{tab:twistE38} list the twisted fluid runs behind the twist averages, and Table~\ref{tab:sigma} the variance of the local energy per electron of each run, a measure of how close each wave function is to an eigenstate.

\begin{table}[htb]
  \caption{Twisted fluid runs at $N = 54$: energy relative to the equal-training $\theta = 0$ control, $E(\boldsymbol\theta) - E(0)$, and the free-electron shift $\Delta\THF$ ($\uHae$). Twists 1--8 as in Table~\ref{tab:twists}. Last row: the control energy $E(0)$.}
  \label{tab:twistE}
  \centering
  \setlength{\tabcolsep}{6pt}\renewcommand{\arraystretch}{1.2}
  \begin{tabular}{c cc cc cc}
    \toprule
    & \multicolumn{2}{c}{$\rs = 85$} & \multicolumn{2}{c}{$\rs = 100$} & \multicolumn{2}{c}{$\rs = 105$} \\
    \cmidrule(lr){2-3} \cmidrule(lr){4-5} \cmidrule(lr){6-7}
    twist & $E - E(0)$ & $\Delta\THF$ & $E - E(0)$ & $\Delta\THF$ & $E - E(0)$ & $\Delta\THF$ \\
    \midrule
    1 & 3.44 & 6.50 & 2.21 & 4.70 & 2.06 & 4.26 \\
    2 & 4.00 & 7.59 & 2.74 & 5.49 & 2.48 & 4.98 \\
    3 & 3.01 & 6.04 & 2.10 & 4.36 & 1.92 & 3.96 \\
    4 & 4.08 & 5.97 & 2.76 & 4.31 & 2.48 & 3.91 \\
    5 & 2.68 & 3.22 & 1.85 & 2.32 & 1.70 & 2.11 \\
    6 & 3.10 & 5.07 & 2.10 & 3.66 & 1.90 & 3.32 \\
    7 & 3.80 & 5.70 & 2.51 & 4.12 & 2.31 & 3.73 \\
    8 & 3.15 & 6.05 & 2.07 & 4.37 & 1.90 & 3.97 \\
    \midrule
    $E(0)$ & \multicolumn{2}{c}{$-8948.26$} & \multicolumn{2}{c}{$-7698.30$} & \multicolumn{2}{c}{$-7357.07$} \\
    \bottomrule
  \end{tabular}
\end{table}

\begin{table*}[htb]
  \caption{Twisted fluid runs in the larger cells, as Table~\ref{tab:twistE}. $N = 66$: twists 3 and 4 replaced by $(0.2153, 0.2934, 0.3689)$ and $(0.1492, 0.1570, 0.4867)$, since twists 3 and 4 of Table~\ref{tab:twists} cut through nearly degenerate levels at this $N$. $N = 114$, $\rs = 100$: twist 1 from a second random seed. --: not computed. $N = 186$: the $\theta = 0$ control and twists 1, 2, 5 and 7 trained from scratch with the $\Gamma$ recipe (2500 steps), the control and twists 5 and 7 with the local energy clipped in the gradient. The control and twist 7 are evaluated at step 2200, since their last 300 steps developed a heavy tail in the local energy.}
  \label{tab:twistE_large}
  \centering
  \setlength{\tabcolsep}{4.5pt}\renewcommand{\arraystretch}{1.2}
  \begin{tabular}{c cc cc cc cc cc}
    \toprule
    & \multicolumn{2}{c}{$N = 66$, $\rs = 100$} & \multicolumn{2}{c}{$N = 114$, $\rs = 85$} & \multicolumn{2}{c}{$N = 114$, $\rs = 100$}
    & \multicolumn{2}{c}{$N = 114$, $\rs = 105$} & \multicolumn{2}{c}{$N = 186$, $\rs = 100$} \\
    \cmidrule(lr){2-3} \cmidrule(lr){4-5} \cmidrule(lr){6-7} \cmidrule(lr){8-9} \cmidrule(lr){10-11}
    twist & $E - E(0)$ & $\Delta\THF$ & $E - E(0)$ & $\Delta\THF$ & $E - E(0)$ & $\Delta\THF$ & $E - E(0)$ & $\Delta\THF$ & $E - E(0)$ & $\Delta\THF$ \\
    \midrule
    1 & $-0.45$ & 1.13 & $-1.73$ & $-2.97$ & $-1.11$ & $-2.15$ & $-0.89$ & $-1.95$ & $+0.27$ & 0.78 \\
    2 & $-0.22$ & 0.77 & $-1.40$ & $-2.48$ & $-0.85$ & $-1.79$ & $-0.65$ & $-1.63$ & $+0.41$ & 1.05 \\
    3 & $-0.23$ & 0.77 & -- & -- & -- & -- & -- & -- & -- & -- \\
    4 & $-0.38$ & 0.99 & -- & -- & -- & -- & -- & -- & -- & -- \\
    5 & $-0.22$ & 0.84 & $-0.53$ & $-1.46$ & $-0.23$ & $-1.06$ & $-0.12$ & $-0.96$ & $-0.29$ & 0.16 \\
    6 & $-0.19$ & 1.15 & $-1.49$ & $-2.52$ & $-0.96$ & $-1.82$ & $-0.76$ & $-1.65$ & -- & 0.50 \\
    7 & $-0.31$ & 1.06 & -- & -- & -- & -- & -- & -- & $+0.15$ & 0.65 \\
    8 & $-0.05$ & 1.03 & -- & -- & -- & -- & -- & -- & -- & -- \\
    \midrule
    $E(0)$ & \multicolumn{2}{c}{$-7694.59$} & \multicolumn{2}{c}{$-8932.98$} & \multicolumn{2}{c}{$-7686.80$} &
    \multicolumn{2}{c}{$-7346.86$} & \multicolumn{2}{c}{$-7684.14$} \\
    \bottomrule
  \end{tabular}
\end{table*}

\begin{table}[htb]
  \caption{Twisted fluid runs at $N = 38$, $\rs = 100$, as Table~\ref{tab:twistE}: control and twists trained from scratch with the same protocol (5000 steps). Twists 4 and 6 of Table~\ref{tab:twists} are replaced by $(0.0368, 0.0675, 0.2423)$ and $(0.2153, 0.2934, 0.3689)$, since they cut through nearly degenerate levels at this $N$. Last row: the control energy $E(0)$.}
  \label{tab:twistE38}
  \centering
  \setlength{\tabcolsep}{6pt}\renewcommand{\arraystretch}{1.2}
  \begin{tabular}{c cc}
    \toprule
    twist & $E - E(0)$ & $\Delta\THF$ \\
    \midrule
    1 & 1.83 & 4.27 \\
    2 & 2.47 & 4.94 \\
    3 & 2.03 & 4.20 \\
    4' & 1.41 & 2.87 \\
    5 & 0.97 & 2.39 \\
    6' & 2.61 & 4.81 \\
    7 & 0.95 & 3.41 \\
    8 & 2.21 & 4.66 \\
    \midrule
    $E(0)$ & \multicolumn{2}{c}{$-7704.20$} \\
    \bottomrule
  \end{tabular}
\end{table}

\begin{table}[htb]
  \caption{Variance of the local energy per electron, $v = \mathrm{Var}(E_L)/N$ ($10^{-9}\,\mathrm{Ha}^2$), from inference runs at fixed parameters (1000 steps, $2000$ for the $N = 186$ control, the spread of the per-electron local energy over the $W = 2048$ walkers measured directly at every logged step), $\Gamma$ point, simple-cubic cells. $\mathrm{Var}(E_L)$ is extensive, so $v$ is the same at every $N$ for a wave function of the same quality, and $N v$ is the total variance of Table~\ref{tab:fcc}. Fluid $N = 114$ and $186$: the $\theta = 0$ controls ($N = 186$, $\Gamma$ run: $v = 4.31$). Fcc $N = 130$ at $\rs = 100$: $v = 4.58$. Fcc $N = 226$: $v = 5.4$.}
  \label{tab:sigma}
  \centering
  \setlength{\tabcolsep}{7pt}\renewcommand{\arraystretch}{1.2}
  \begin{tabular}{r cccc c cc cc}
    \toprule
    & \multicolumn{4}{c}{fluid} & & \multicolumn{4}{c}{crystal} \\
    \cmidrule(lr){2-5} \cmidrule(lr){7-10}
    & \multicolumn{2}{c}{$N = 54$} & $N = 114$ & $N = 186$ & & $N = 16$ & \multicolumn{2}{c}{$N = 54$} & $N = 128$ \\
    \cmidrule(lr){2-3} \cmidrule(lr){4-4} \cmidrule(lr){5-5} \cmidrule(lr){7-7} \cmidrule(lr){8-9} \cmidrule(lr){10-10}
    $\rs$ & $T = 3$ & $T = 4$ & $T = 3$ & $T = 3$ & & $T = 3$ & $T = 3$ & $T = 4$ & $T = 3$ \\
    \midrule
    85  & 4.84 & 4.46 & 6.03 & -- & & 0.582 & 2.76 & 2.60 & 2.71 \\
    100 & 2.93 & 2.61 & 4.24 & 4.33 & & 0.237 & 0.546 & 0.486 & 1.14 \\
    105 & 2.47 & 2.06 & 3.12 & -- & & 0.112 & 0.362 & 0.357 & 0.933 \\
    120 & 1.77 & 1.55 & 2.20 & -- & & 0.057 & 0.149 & -- & 0.206 \\
    150 & 1.02 & -- & 1.15 & -- & & 0.012 & 0.040 & -- & 0.147 \\
    \bottomrule
  \end{tabular}
\end{table}

\end{document}